%% file: main.tex
\documentclass[sigconf,nonacm,9pt]{acmart}
\setcopyright{none}
\renewcommand\footnotetextcopyrightpermission[1]{}
\AtBeginDocument{%
  }

\input{commands}
\begin{document}

\title{\sysname: Secure Group Pairing in Extended Reality Through Multimodal User Interactions}

\author{Chandrika Mukherjee}
\authornote{Both authors contributed equally to this research.}
\affiliation{%
  \institution{Purdue University}
  \city{West Lafayette}
  \state{Indiana}
  \country{USA}}
\email{cmukherj@purdue.edu}

\author{Reham Mohamed Aburas}
\authornotemark[1]
\affiliation{%
  \institution{American University of Sharjah}
  \city{Sharjah}
  \country{United Arab Emirates}}
\email{raburas@aus.edu}

\author{Habiba Farrukh}
\affiliation{%
  \institution{University of California, Irvine}
  \city{Irvine}
  \state{California}
  \country{USA}}
\email{habibaf@uci.edu}

\author{Abdullah Imran}
\affiliation{%
  \institution{Purdue University}
  \city{West Lafayette}
  \state{Indiana}
  \country{USA}}
\email{imran8@purdue.edu}

\author{Antonio Bianchi}
\affiliation{%
  \institution{Purdue University}
  \city{West Lafayette}
  \state{Indiana}
  \country{USA}}
\email{antoniob@purdue.edu}

\author{Z. Berkay Celik}
\affiliation{%
  \institution{Purdue University}
  \city{West Lafayette}
  \state{Indiana}
  \country{USA}}
\email{zcelik@purdue.edu}

\input{content/abstract}


\maketitle
\pagestyle{plain}

\input{content/introduction}        %
\input{content/background}  %
\input{content/motivation}               %
\input{content/design_challenges}
\input{content/overview}
\input{content/design}              %
\input{content/implementation}      %
\input{content/evaluation}          %
\input{content/discussion} %
\input{content/related_work}

\input{content/conclusion}          %

\bibliographystyle{ACM-Reference-Format}
\bibliography{ref}
\setcounter{table}{0}
\setcounter{figure}{0}
\renewcommand{\thetable}{A.\arabic{table}}
\renewcommand{\thefigure}{A.\arabic{figure}}
\input{content/appendix}
\end{document}

%% file: commands.tex
\usepackage{amsthm}
\microtypesetup{expansion=false}
\usepackage{multirow}
\theoremstyle{definition}
\makeatletter
\def\thm@space@setup{\thm@preskip=1pt
\thm@postskip=1pt}
\makeatother

\usepackage{algorithm}
\usepackage{siunitx}
\usepackage{algpseudocode}

\usepackage{amsfonts}

\usepackage{enumitem}

\usepackage{subcaption}
\usepackage{pifont}
\usepackage{makecell}
\usepackage{tabularx}
\definecolor{Silver}{rgb}{0.752,0.752,0.752}

\newcommand{\cmark}{\ding{51}}%
\newcommand{\xmark}{\ding{55}}%

\usepackage{xspace}

\usepackage{ifthen}

\newcommand{\shortsectionBf}[1]{\vspace{2pt}
\noindent {\bf #1}}

\mathchardef\mhyphen="2D

\makeatletter
\def\thickhline{%
  \noalign{\ifnum0=`}\fi\hrule \@height \thickarrayrulewidth \futurelet
   \reserved@a\@xthickhline}
\def\@xthickhline{\ifx\reserved@a\thickhline
               \vskip\doublerulesep
               \vskip-\thickarrayrulewidth
             \fi
      \ifnum0=`{\fi}}
\makeatother

\newlength{\thickarrayrulewidth}
\usepackage{listings}
\usepackage{colortbl}
\definecolor{light-gray}{gray}{0.95}

\colorlet{punct}{red!60!black}
\definecolor{background}{HTML}{EEEEEE}
\definecolor{delim}{RGB}{20,105,176}
\colorlet{numb}{magenta!60!black}

\lstdefinelanguage{json}{
    basicstyle=\footnotesize\ttfamily,
    numbers=left,
    numberstyle=\scriptsize,
    stepnumber=1,
    numbersep=2pt,
    showstringspaces=false,
    breaklines=true,
    frame=lines,
    xleftmargin=1em,
    backgroundcolor=\color{background},
    literate=
     *{0}{{{\color{numb}0}}}{1}
      {1}{{{\color{numb}1}}}{1}
      {2}{{{\color{numb}2}}}{1}
      {3}{{{\color{numb}3}}}{1}
      {4}{{{\color{numb}4}}}{1}
      {5}{{{\color{numb}5}}}{1}
      {6}{{{\color{numb}6}}}{1}
      {7}{{{\color{numb}7}}}{1}
      {8}{{{\color{numb}8}}}{1}
      {9}{{{\color{numb}9}}}{1}
      {:}{{{\color{punct}{:}}}}{1}
      {,}{{{\color{punct}{,}}}}{1}
      {\{}{{{\color{delim}{\{}}}}{1}
      {\}}{{{\color{delim}{\}}}}}{1}
      {[}{{{\color{delim}{[}}}}{1}
      {]}{{{\color{delim}{]}}}}{1},
}

\newcommand{\sysname}{\textsc{StareToPair}\xspace}
\newcommand{\gazeloc}{\textsc{GazeLoc}\xspace}

\lstdefinelanguage{JavaScript}{
  keywords={function, const, let, var, if, else, for, return, new, this, true, false, null},
  sensitive=true,
  morecomment=[l]{//},
  morecomment=[s]{/*}{*/},
  morestring=[b]',
  morestring=[b]"
}

\usepackage{tikz}
\usetikzlibrary{arrows.meta,calc}

\usepackage{pifont}
\newcommand{\cnum}[1]{\ding{\numexpr181+#1\relax}}

%% file: content/abstract.tex
\begin{abstract}
In collaborative extended reality (XR) sessions, co-located users share sensitive content over a wireless network.
The headsets meet ad hoc, with no pre-shared secrets or trust infrastructure, so a device cannot tell a participant from a bystander, and an adversary that joins the session can read or manipulate what the group shares.
Existing pairing approaches either take longer with every added user or assume the adversary cannot both observe the out-of-band channel, such as a shown gesture or a spoken code, and control the network.
We present \sysname, a system that pairs an entire group of XR headsets at once using only their built-in sensors.
One user designates the area where the group stands and performs a single hand gesture, and the others follow it with their eyes.
Since an adversary can follow the same public gesture, \sysname{} checks where the gaze comes from, not only whether it follows the gesture.
Our key insight is that a user's gaze rays following the gesture trace back to that user's eyes, so \sysname{} recovers each user's position from their gaze and delivers the group key only to devices whose position matches that of a group member.
Because one public gesture serves all users, pairing time barely grows with group size.
We evaluate \sysname{} on HoloLens~2 with 32 participants.
Four users pair simultaneously with 98.3\% success in 10.7\,s, and participants find \sysname{} easy to use.
We further evaluate \sysname{}'s localization accuracy, its pairing success across different users and random gestures, and its scalability to simulated groups of up to 11 users.
\sysname{} rejects every impersonation attempt by a co-located adversary with its own headset, and we formally verify its resilience to eavesdropping, replay, and impersonation.
Our evaluation shows that \sysname{} is a fast, scalable, and usable path to secure group collaboration in XR.
\end{abstract}

%% file: content/introduction.tex
\section{Introduction}
\label{sec:intro}
Extended reality (XR) overlays interactive virtual content onto the user's physical surroundings through head-mounted displays such as the Microsoft HoloLens~2~\cite{hololens2}, Apple Vision Pro~\cite{visionpro}, and Meta Quest~3~\cite{quest3}.
Each headset tracks the wearer's head with visible-light cameras and an inertial measurement unit (IMU).
A depth camera tracks the hands and maps the surrounding space, and a microphone array captures voice.
Many headsets also track the eyes with infrared (IR) cameras.
These sensors keep virtual content anchored in place as the wearer moves.
They also let the wearer interact through head motion, hands, gaze, and voice.
XR applications now span gaming~\cite{sabercity, housedefender}, education and training~\cite{hughes2005mixed, chemVR}, and healthcare~\cite{gerup2020augmented, hololenssurgery}.

XR headsets are increasingly used to host collaborative sessions~\cite{sereno2020collaborative, galaxyxr}.
For example, an instructor and a room of students in a Holo\-Anatomy class walk around the same holographic body, each viewing it from their own position~\cite{holoanatomy}.
In operating rooms, surgeons have begun wearing XR headsets and sharing the surgical view with their teams~\cite{visionprosurgery, adventhealthsurgery}.
The U.S. Army continues to develop XR headsets that give soldiers shared situational awareness~\cite{andurilivas, armyivas}.
Design and engineering teams hold holographic reviews around shared 3D models~\cite{campfire3d, lee2020shared}.
This content, from patient anatomy to tactical data, is often sensitive, and it travels over a wireless network shared with nearby bystanders.
To protect it, the headsets need a shared key.
Yet the headsets meet ad hoc.
They share no prior trust, common accounts, public-key infrastructure, or pre-provisioned secrets, so a headset cannot tell whether a nearby device belongs to a participant or a bystander.

\begin{figure}[t]
\centering
\begin{subfigure}{\linewidth}
  \centering
  \includegraphics[width=0.9\linewidth]{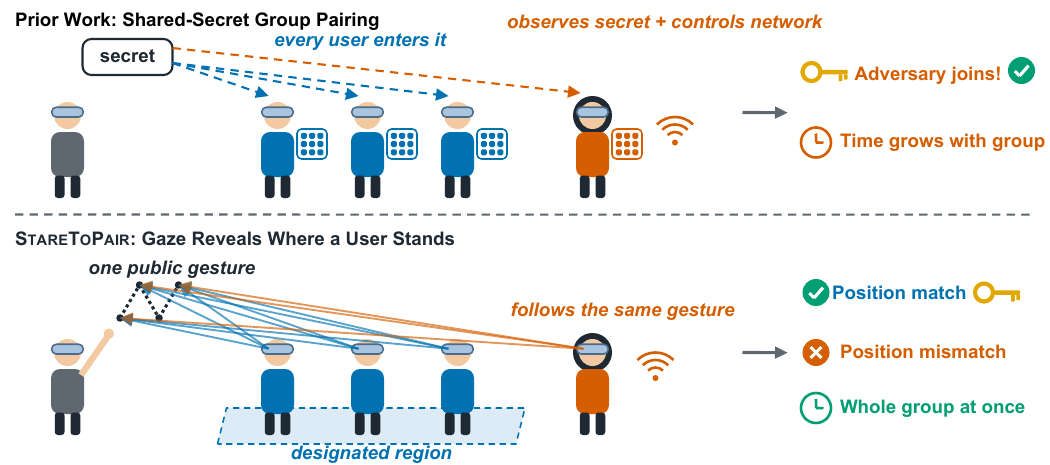}
\end{subfigure}%
\caption{Comparison between prior group pairing and \sysname{}.}
\label{fig:problem}
\end{figure}

In a collaborative XR session, this gap lets an adversary read or alter what the group shares.
A passive adversary that recovers the key from captured messages learns whatever the group shares, from a patient's scans during surgery to a unit's positions in the field.
An active adversary can record the messages exchanged in an earlier pairing and resend them to get its device accepted in a later one.
It can also set up its own session that legitimate participants mistakenly join, or get its own device accepted into the legitimate session alongside them.
Once accepted, the adversary can write to the session, inserting or moving holograms that every member sees anchored in the shared room.
A manipulated hologram can mislead what members believe and how they act~\cite{lebeck2018towards, cheng2023exploring}.
Protections for shared XR content, such as access control that limits who can view or move each hologram, do not prevent this, since they assume the devices are already securely paired and give an accepted adversary that participant's permissions~\cite{ruth2019secure}.

Existing pairing approaches either take longer with every added user or assume the adversary cannot both observe the out-of-band channel, the visual or audio channel that carries the pairing secret, and control the network (Figure~\ref{fig:problem}, top).
A shared PIN must be entered by every user, and while gaze typing can hide the entry from onlookers~\cite{kopacsi2024gazelock} and headsets support selecting keys by gaze~\cite{visionproinput}, the PIN must first reach every user over a channel the adversary can also observe.
HoloPair~\cite{sluganovic2017holopair} pairs only two headsets at a time, so a group must repeat it for every member and then combine the pairwise keys into one group key.
Group schemes either assume the adversary cannot use the out-of-band channel and the network at once or trust everyone in the room.
GazePair~\cite{corbett2023gazepair} has every participant enter key cues spoken by the host, so the group waits for the last entry, and assumes the adversary cannot hear the cues while also controlling the network.
Tap-Pair~\cite{sluganovic2020tap} derives the key from a secret point in the room that the users agree on, and assumes the adversary is not in the room to see it.

A scheme that avoids both limits faces several challenges.
A headset sees nearby people through its sensors but receives pairing requests only from devices on the network, so the scheme must find evidence that links each device to a person who is present.
This evidence must hold against an adversary that uses both the out-of-band channel and the network.
The scheme must also verify the whole group at once, so that pairing time does not grow with every added user.

We present \sysname, a system that pairs a group of XR headsets simultaneously using only their built-in sensors (Figure~\ref{fig:problem}, bottom).
In \sysname{}, one user, the initiator, performs a hand gesture, and the other users follow the moving hand with their eyes.
Following the gesture alone does not prove membership, since a co-located adversary can follow the same public gesture with its own headset and produce equally consistent gaze data.
A device could also report where its user stands, but then an adversary could simply report a group member's position.
\sysname{} therefore needs evidence of where each device's user actually stands.
Our key insight is that gaze provides this evidence, since the gaze rays recorded over the gesture, traced back, meet at the user's eyes.
The initiator designates the area where the group stands, and its headset records the positions of the people in that area, without knowing which devices belong to them.
\sysname{} accepts a device only when its gaze follows the gesture and the position recovered from that gaze matches one of these recorded positions.
An adversary outside the area can follow the gesture with its own headset, but its gaze localizes the adversary, not the group member it claims to be.
Since the check relies on physical position rather than on a secret, the pairing can run in the open and stay secure even when the adversary watches the gesture and controls the network.

\sysname{} first uses the initiator's headset to measure where each group member stands in the designated area.
The initiator then announces a fresh random gesture, signed with its private key, and performs it while the other users follow it.
Each user checks that the gesture it observes matches the signed one, so an adversary cannot pose as the initiator.
The gesture changes in every session, so gaze recorded in an earlier pairing does not match it and replay attempts also fail.
\gazeloc{}, our gaze-ray localization component, recovers each user's position from their gaze, and \sysname{} delivers the group key only to devices whose position matches a measured one, so an adversary cannot pose as a group member.
The gaze data and the key travel encrypted, so an eavesdropper recovers neither.
Beyond security, one gesture serves the whole group, so pairing time barely grows with group size.
To the best of our knowledge, \sysname{} is the first system to pair a group of XR headsets with one public gesture.

We implement \sysname{} on HoloLens~2 headsets, using only their built-in sensing and a server for verification.
We evaluate \sysname{} in an IRB-approved user study with 32 participants.
A group of four users pairs simultaneously with 98.3\% success in 10.7\,s.
Across 14 pairs of users standing 1 to 4.5\,m from the initiator, pairing reaches 98.10\% average success.
Even with random gestures, accuracy stays high at 95.4\%.
\gazeloc{} localizes users with a median error of 0.17\,m.
In simulation, groups of up to 11 users pair in 10.8\,s, since only network delay grows with the group.
Participants found both following the gesture and performing it easy, rating them 4.33 and 4.64 out of 5.
Every impersonation attempt by an adversary with its own headset is rejected, at 2 to 4\,m from the legitimate user, and we formally verify resilience to eavesdropping, replay, and impersonation.

In summary, we make the following contributions:
\begin{itemize}
  \item We introduce \sysname{}, a system that pairs an entire group of XR headsets with one public hand gesture, verifying every user at once in a time that barely grows with group size.
  \item We design \gazeloc{}, a gaze-ray localization component that recovers where a user stands from the gaze recorded while following the gesture, linking each device to its wearer's position.
  \item We implement \sysname{} on commodity HoloLens~2 headsets and evaluate it with 32 participants, covering pairing success, localization accuracy, scalability, and usability.
  \item We analyze the security of \sysname{} through staged attacks and formal verification against eavesdropping, replay, and impersonation.
\end{itemize}

%% file: content/background.tex
\begin{table*}[t]
  \centering
  \caption{Comparison of pairing approaches for co-located XR headsets. $^{*}$Group extension proposed but not evaluated.}
  \label{tab:motivation}
  \small
  \begin{tabular*}{\textwidth}{@{\extracolsep{\fill}}lcccclcl@{}}
    \toprule
    Approach & Design & \makecell{Users\\evaluated} & \makecell{Success\\(\%)} & \makecell{Pairing\\time (s)} & \makecell[l]{Time with\\group size} & \makecell{Out-of-band\\and network} & Assumption \\
    \midrule
    HoloPair~\cite{sluganovic2017holopair} & Pairwise & 2 & 98 & 8--9 per pair & Grows, one run per member & \cmark & \makecell[l]{Users notice any\\visual intrusion} \\
    Tap-Pair~\cite{sluganovic2020tap} & Pairwise$^{*}$ & 2 & $>$90 & -- & Not evaluated & \xmark & Adversary not in room \\
    GazePair~\cite{corbett2023gazepair} & Group & 2, 3 & 98.3, 96.6 & 9.02, 12.58 & Grows, waits for last member & \xmark & \makecell[l]{Adversary cannot hear\\cues while on network} \\
    \bottomrule
  \end{tabular*}
\end{table*}
\section{Background}\label{sec:background}
\shortsectionBf{Extended Reality Sensing.}
XR headsets sense both the surrounding space and the wearer, so they can anchor virtual content in the physical world and respond to the wearer's input.
Commercial XR headsets include Microsoft HoloLens~2~\cite{hololens2}, Apple Vision Pro~\cite{visionpro}, Samsung Galaxy XR~\cite{galaxyxr}, and Meta Quest~3~\cite{quest3}.
To sense the space, these headsets map nearby surfaces with a depth sensor.
To sense the wearer, they track head motion with outward-facing cameras and inertial measurement units (IMUs).
The same cameras and depth sensors track the wearer's hands, so hand gestures replace controllers as the main input on most of these headsets.
HoloLens~2, Vision Pro, and Galaxy XR also track the eyes with inward-facing cameras, so the wearer can select content by looking at it.
These eye cameras also authenticate the wearer by iris recognition.
All of these headsets carry microphone arrays for voice input.

\shortsectionBf{HoloLens~2 Sensors and APIs.}
HoloLens~2~\cite{hololens2} carries four gray\-scale visible-light cameras for head tracking, two infrared eye-trac\-king cameras, a 1-megapixel time-of-flight depth sensor, an IMU, an 8-megapixel RGB photo/video (PV) camera, and a five-channel microphone array.
The depth sensor operates in two modes~\cite{ungureanu2020hololens}.
The short-throw Articulated HAnd Tracking (AHAT) mode runs at 45\,fps and supports hand tracking up to 1\,m from the device, and the long-throw mode runs at 1--5\,fps and senses farther depth for spatial mapping.
Applications do not read most of these sensors directly.
Raw frames from the grayscale cameras, the depth sensor, and the IMU are available only through Research Mode, which is intended for research rather than deployed applications.
Instead, standard APIs expose what the system computes from them.
The locatable camera API~\cite{locatablecamera} delivers PV camera frames tagged with the camera's pose in the world, and the spatial mapping API returns a mesh of the surrounding surfaces.
Through the Mixed Reality Toolkit (MRTK)~\cite{mrtkhandtracking, mrtkhandjoints}, the headset reports each hand as 26 joints, from the wrist and palm to each fingertip.
For every joint, it reports a pose, a 3D position $P = (x, y, z)$ together with an orientation, updated as the hand moves.

The extended eye-tracking AP\-I~\cite{extendedeyetracking} returns gaze readings at 30, 60, or 90\,fps, for the combined gaze and for each eye.
Each reading describes the gaze as a ray.
The gaze origin $G = (x, y, z)$ is the ray's starting point, between the wearer's eyes for the combined gaze, and the gaze direction $\vec{d}$ is a unit vector that points where the wearer is looking.
The point the wearer looks at lies along this ray, at $G + s\,\vec{d}$ for some distance $s \ge 0$.

To share holograms, headsets must also agree on positions in the room.
A spatial anchor~\cite{spatialanchors} provides this agreement, as a fixed point in the physical world that the headset keeps track of over time.
Applications attach virtual content to an anchor so the content stays in place as the wearer moves.
Headsets that share an anchor see content at the same physical location and describe any position in one shared coordinate frame.

%% file: content/motivation.tex
\section{Problem Statement and Threat Model}\label{sec:model}
\subsection{Motivation}\label{sub:motivation}
A collaborative XR session joins co-located headsets that have never met, and every message of the session crosses a shared wireless network that others can listen to.
Participants can see who stands in the room, but sight does not tell them which device on the network belongs to which person.
An adversary in the room can exploit this gap.
For example, consider a surgical team that pairs its headsets while a visitor's headset observes the pairing and shares the hospital's wireless network.
If the visitor recovers the group key from the messages it captures, it reads the patient's scans as the team views them.
If it poses as the device that sets up the session, team members may join its session instead, and every later message passes through it.
If it is accepted as a participant, it can write to the content that every member sees~\cite{slocum2024doesnt, mengascini2024big}, such as a false overlay on the patient's anatomy that the whole team sees in the same spot.
Manipulated XR content can also redirect users' clicks, capture what they type, block their interaction with genuine content, erase safety warnings, and lead them to download malware~\cite{cheng2024user, mukherjee2025shadowed}.
A pairing scheme for this setting must therefore resist an adversary that both observes the out-of-band channel and controls the network, and it must pair the whole group with almost no added time for each member.

Table~\ref{tab:motivation} compares existing pairing approaches against these requirements, with the number of users and the pairing time as reported in each paper.
HoloPair~\cite{sluganovic2017holopair} binds two headsets through a gesture that one user traces and the other checks against a hologram rendered privately inside each headset.
It withstands an adversary that watches the gesture and controls the network, but it pairs only two devices per run.
A group must therefore repeat it for every member and then combine the pairwise keys into one group key.
GazePair~\cite{corbett2023gazepair} has the host speak key cues aloud and every participant enter them by gaze, so the group waits for the last entry, and it assumes the adversary cannot hear the cues while also controlling the network.
Tap-Pair~\cite{sluganovic2020tap} derives the key from a point in the room the users agree on and assumes the adversary is not in the room to see it.
Their reported success also varies, from 98\% for HoloPair to over 90\% for Tap-Pair, which drops in larger rooms, and from 98.3\% to 96.6\% for GazePair as its group grows from two users to three.

Each of these approaches relies on something the adversary cannot obtain or alter, either a secret it cannot observe or a channel it cannot tamper with unnoticed (Table~\ref{tab:motivation}).
A scheme that pairs a whole group at once cannot rely on a secret, since whatever every member observes, an adversary in the room observes too.
It must instead verify each device by its user's position, which the adversary cannot fake without taking that user's place.

\subsection{Problem Statement}\label{sub:problem}
We define the setting of the group pairing problem and the goals a solution must meet.
A group of $k+1$ co-located users seeks to establish a shared key for its XR session (Figure~\ref{fig:threat}a).
One user leads the pairing, the \emph{initiator} $A$, and the remaining $k$ users, the \emph{group users} $B_1,\dots,B_k$, join it.
Every device is a commodity XR headset with eye tracking, hand tracking, and a depth camera, and all devices share a local wireless network and a spatial anchor that fixes a common world coordinate frame~\cite{spatialanchors}.
No PKI, pre-shared secrets, or common accounts exist among the devices.
$A$ designates the region $R$ of physical space where the group stands, authorizing exactly the people within it.
Designation alone does not solve the problem, since it identifies people in $A$'s camera view, while pairing requests arrive from devices on the network, and nothing ties a request to the person wearing the device that sent it.
The problem is therefore to deliver a group key to exactly the devices worn by the people in $R$.
A solution must give the key to every group user's device in $R$, keep it from every other device, and add almost no pairing time for each added user.

\subsection{Threat Model}\label{sub:threat}
\begin{figure}[t]
  \centering
  \includegraphics[width=0.8\linewidth]{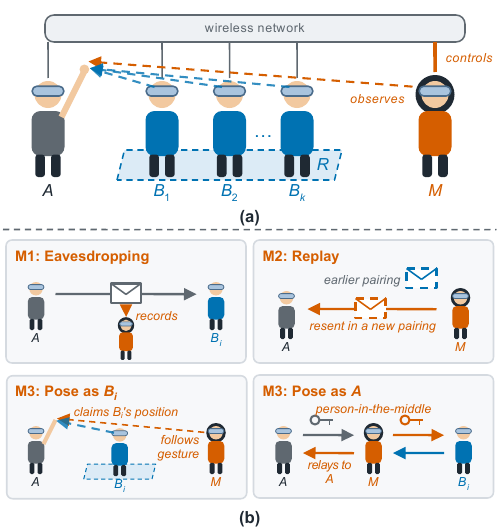}
\caption{Threat model. (a) Pairing setup with co-located adversary $M$. (b) Attacks by $M$. Dashed arrows show gaze, and solid arrows show network messages.}
  \label{fig:threat}
\end{figure}

We consider an adversary $M$ co-located with the group but outside the designated region $R$, carrying its own commodity XR headset (Figure~\ref{fig:threat}a).
$M$ observes the out-of-band channel, since everything the participants do and where they stand is in plain view.
$M$ also controls the wireless network~\cite{dolev1983security}.
It can capture or block every message between the initiator $A$ and the group users $B_1,\dots,B_k$, resend messages from earlier pairings, send its own messages as $A$ or as a group user $B_i$, and alter or forward messages so that $A$ and each $B_i$ unknowingly communicate through $M$.
It thus holds the out-of-band channel and the network at the same time, the combination that prior group schemes rule out.
$M$ knows the protocol and aims to obtain or control the group key, either from the messages it captures or by getting its own device accepted as a group user or as the initiator.
We assume that the headsets of the users participating in the pairing are uncompromised and that standard cryptographic primitives are secure.
We assume that the gaze data in any response a headset creates, including $M$'s, comes from that headset's own eye-tracking sensor.
$M$ can launch the following attacks, shown in Figure~\ref{fig:threat}b.

\shortsectionBf{M1: Eavesdropping.} $M$ passively records the pairing (Figure~\ref{fig:threat}b, top left).
It watches the participants and captures every message on the network, across as many pairings as it likes.
From these recordings, $M$ tries to recover the group key or the sensor data the messages carry.

\shortsectionBf{M2: Replay.} $M$ actively reuses what it has recorded (Figure~\ref{fig:threat}b, top right).
In a later pairing, $M$ resends a group user's past messages as its own, or resubmits its own messages from an earlier pairing.
This attack needs only control of the network, since $M$ resends recorded messages unchanged.

\shortsectionBf{M3: Impersonation.} $M$ actively joins a live pairing and claims an identity it does not hold, either a group user's or the initiator's.
To pose as a group user $B_i$, $M$ follows the gesture with its own headset from where it stands, exactly as a group user would, and claims $B_i$'s position in $R$, so that its device receives the key meant for $B_i$ (Figure~\ref{fig:threat}b, bottom left).
To pose as the initiator, $M$ sends its own key material in $A$'s name, as a new message or by replacing the key in $A$'s messages in transit, so that the group users accept $M$'s key instead of $A$'s.
If $M$ also forwards the group users' responses to $A$, every message passes through $M$, a person-in-the-middle attack (Figure~\ref{fig:threat}b, bottom right).

A group member who misuses the key after pairing falls outside the model. 
\sysname{} protects the group key even when $M$ jams the network or blocks messages, and then the group can pair again.

%% file: content/design_challenges.tex
\subsection{Design Challenges}
\label{sec:design:challenges}
\shortsectionBf{C1: Verifying Users with a Public Gesture.} Every user must see the gesture to follow it, so the gesture cannot be secret.
$M$ sees it as clearly as any group user and can follow it with its own headset.
A response that matches the gesture therefore says nothing about who sent it.
Verification must instead rely on evidence that $M$ cannot produce just by watching the gesture.

\shortsectionBf{C2: Pairing Time at Group Scale.} If each user adds a step of their own, pairing time grows with the group.
Group pairing is worthwhile only if adding a user adds almost no time.
All users must therefore be verified at once.

\shortsectionBf{C3: Noise in Sensor Data.} Headset sensor data is noisy, and users add to the noise as they move.
Heads turn, bodies sway, and the eyes drift or are pulled away by distractions such as a person walking by.
An estimate built on the raw data then carries large errors and rejects legitimate users.
Verification must remove unreliable samples without rejecting the user.

\shortsectionBf{C4: Usable and Secure Gestures.} The gesture must be easy to perform and to follow, yet hard for $M$ to predict.
With too little randomness, gestures repeat across sessions, and $M$ can resubmit a response recorded in an earlier pairing.
With too much complexity, users follow it less accurately and pairing slows.
The gesture generator must balance both.

%% file: content/overview.tex
\section{System Overview}
\label{sec:overview}
\begin{figure}[t]
  \centering
  \includegraphics[width=0.8\linewidth]{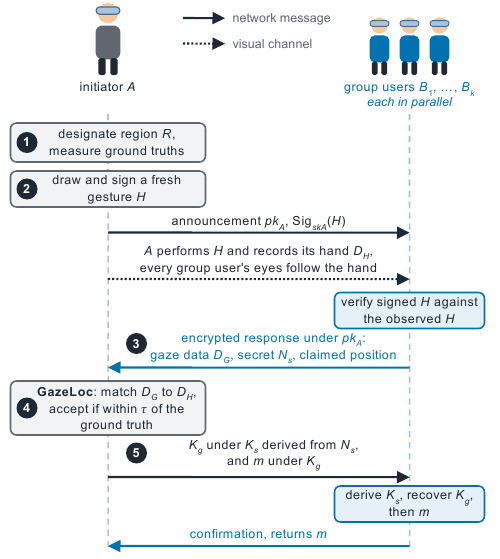}
  \caption{Overview of \sysname{}'s pairing process.}
  \label{fig:overview}
\end{figure}

We propose \sysname, a system that pairs an entire group of XR headsets at once, using only the sensing the devices already carry.
The initiator coordinates the pairing, and every group user takes part by following one hand gesture with their eyes.
Figure~\ref{fig:overview} shows the pipeline, its components numbered {\large\cnum{1}} to {\large\cnum{5}}.
$A$ designates the region $R$ {\large\cnum{1}} (Section~\ref{sec:design:designation}), and $A$'s headset computes a ground-truth position for each person inside $R$.
The gesture generator {\large\cnum{2}} (Section~\ref{sec:design:gesture}) draws a fresh random hand gesture $H$, easy to follow yet unpredictable (C4), and $A$ broadcasts its session public key with a signature of $H$ before any hand moves.
$A$ then performs the hand gesture $H$, and every group user follows the moving hand with their eyes.
Each device verifies the announcement against the hand gesture it observed, which only the device that chose $H$ could have signed in advance, and sends $A$ its gaze data $\mathcal{D}_G$ and a fresh random secret $N_s$, encrypted under the verified key, along with the position it claims to occupy {\large\cnum{3}}.
\gazeloc{} {\large\cnum{4}} (Section~\ref{sec:design:gazeloc}) aligns each gaze recording with the tracked hand trajectory $\mathcal{D}_H$, filters the unreliable rays (C3), recovers the sender's position as the intersection of the remaining rays, and accepts the device only when the recovered position lies within a tolerance $\tau$ of the ground truth at its claimed position (C1).
$A$ distributes the group key $K_g$ to each accepted device under a pairwise key $K_s$ derived from that device's secret {\large\cnum{5}} (Section~\ref{sec:design:keygen}).
One hand gesture serves every user and the responses are verified concurrently, so pairing time barely grows with group size (C2).
All sensing happens on the headsets, and the verifications on both sides, including \gazeloc{}, run on a companion server.

%% file: content/design.tex
\section{\sysname{} Design}\label{sec:design}

We describe each component of \sysname{} in the order the pairing runs them.

\subsection{Group Designation}\label{sec:design:designation}

Designation turns the initiator's intent into position coordinates.
The protocol places a default region $R$ at fixed bounds relative to the shared anchor, and $A$ can adjust it when the setting needs a different area.
$R$ is expressed in the anchor's frame, so every device interprets the same region~\cite{spatialanchors}.
$A$'s headset detects the faces within $R$ and reads each person's 3D position from its depth map, which serves as that person's ground truth in the anchor's frame.

The designation is \sysname{}'s authorization decision.
The people within $R$ are the group $A$ intends to pair with, much as selecting an AirDrop recipient authorizes a transfer.
As in every ad-hoc pairing scheme, the choice of whom to include remains with $A$~\cite{sluganovic2017holopair, sluganovic2020tap}.
$R$ only has to separate the group from bystanders, since a person is either detected inside it or not.

\begin{figure}[t]
  \centering
  \includegraphics[width=0.6\linewidth]{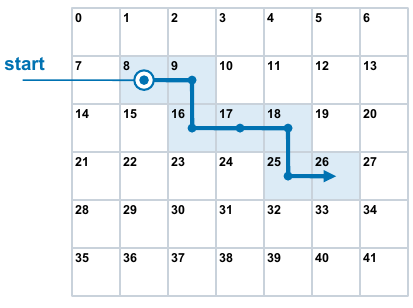}
   \caption{Example hand gesture of length seven on a $6 \times 7$ grid.}
  \label{fig:gesture}
\end{figure}
\subsection{Random Gesture Generation}\label{sec:design:gesture}

$A$ performs the hand gesture $H$ once, and every group user follows it.
$H$ must be easy to perform and to follow, yet random enough that no one can predict it (C4).

\sysname{} adapts a free-form gesture model from mobile authentication~\cite{yang2016free}.
The generator divides the area in front of $A$ into a 2D grid of equal cells and draws a random path of $L$ distinct cells, each step moving to a neighboring cell so the hand moves smoothly and the eyes can follow it steadily.
The path appears only on $A$'s display, marked at the cell centers, and $A$ traces it in one continuous motion.
While $A$ traces, its headset records a fingertip's position $P_{t_i}$ (e.g., middle fingertip) at each time $t_i$, and these samples form the hand trajectory $\mathcal{D}_H = \{(t_i, P_{t_i})\}$.
The cells must be large enough that gestures one cell apart produce distinguishable gaze data, and Section~\ref{sec:eval:setup} gives the cell size and grid placement.

The size of the gesture space bounds how well an adversary can guess $H$, so we count it exactly by enumeration.
A gesture of length $L$ is a start cell followed by $L-1$ moves, each to an unvisited neighboring cell.
For length seven on a $6 \times 7$ grid (Figure~\ref{fig:gesture}), the space holds $984{,}220$ gestures, about $2^{20}$.
A gesture can start at any of the $42$ cells, and each move chooses among the unvisited neighbors, of which an interior cell has up to eight, a border cell five, and a corner cell three.
On average a move has $5.35$ choices, so six moves give $42 \times 5.35^{6} \approx 984{,}220$.
Longer gestures enlarge the space but take longer to perform.
Allowing revisits would roughly double the space, so our count is conservative.
If a path reaches a cell with no unvisited neighbor before it is complete, the generator discards it and draws again, so the count includes only complete gestures.
Each session draws a fresh gesture, so a guess made in advance succeeds with probability about one in a million.

$H$ also authenticates the initiator's key.
Before performing $H$, $A$ broadcasts an announcement with its session public key ($pk_A$) and a signature over $H$ made with its secret key ($\mathrm{Sig}_{sk_A}(H)$), encoded as a bit string through a public dictionary of grid cells.
Only the device that chose $H$ can sign it before it is performed, so group users reject announcements that arrive after the performance begins.
Each group user's device records the performance with its camera, detects $A$'s hand, and maps the traced points to grid cells, since the grid is fixed in the anchor's frame and known to every device.
The same dictionary turns the recovered cells into a bit string, which matches $A$'s when the recovery is exact.
The device checks each announcement's signature against this string and accepts the one key ($pk_A$) whose signature verifies.

\subsection{\gazeloc}\label{sec:design:gazeloc}

\begin{figure}[t]
  \centering
  \includegraphics[width=0.8\linewidth]{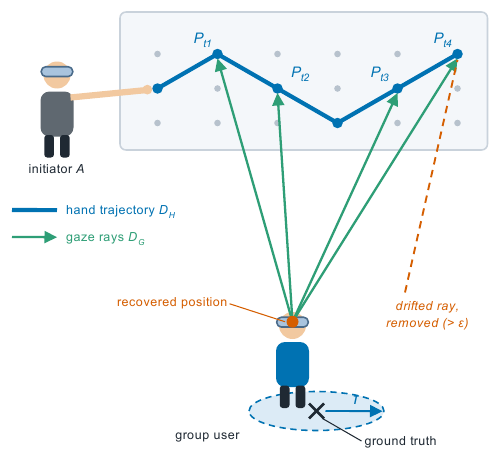}
  \caption{\gazeloc{} localization.}
  \label{fig:gazeloc}
\end{figure}

\gazeloc{} recovers where a user stands from the gaze data recorded while the user follows the hand gesture (Figure~\ref{fig:gazeloc}).
Each gaze reading is a ray that starts at the gaze origin $G$, between the user's eyes, and runs along the gaze direction $\vec{d}$ toward what the user watches (Section~\ref{sec:background}).
As the user follows $A$'s moving hand, $\vec{d}$ changes with the hand, but $G$ remains where the user stands.
Intersecting the rays therefore recovers the user's position, evidence the user's device cannot choose (C1).

Recovering the position from real recordings is more challenging than the geometry suggests.
Eye and hand tracking are both noisy, which shifts where the rays appear to meet.
The two recordings are misaligned in time, since the gaze trails the hand it follows.
The gaze also drifts away from the hand when attention slips or a distraction passes, producing rays that point nowhere near the gesture (C3).
\gazeloc{} is designed to recover the position despite these errors, and Algorithm~\ref{alg:gazeloc} lists the full procedure.

\input{algorithms/gazeloc}
\shortsectionBf{Preprocessing and Alignment.}
\gazeloc{} takes two recordings of the same performance, the hand trajectory $\mathcal{D}_H$ that $A$'s headset records (Section~\ref{sec:design:gesture}) and the gaze recording of a group user.
The gaze recording $\mathcal{D}_G = \{(t', G_{t'}, \vec{d}_{t'})\}$ is the sequence of gaze rays, each a gaze origin $G_{t'}$ and a direction $\vec{d}_{t'}$, that a group user's headset samples while the user follows the hand.
Both recordings are timestamped and expressed in the anchor's frame, so data from different devices is directly comparable.
A sixth-order low-pass Butterworth filter~\cite{selesnick1998generalized} with cutoff $\omega_c$ removes high-frequency noise from each dimension of both recordings, and a moving average with span $f_{MA}$ smooths what remains.
The hand moves to a new grid cell about once per second, and the eyes that follow it move no faster, so we set $\omega_c$ to $2$\,Hz and treat higher frequencies as noise.

Timestamps alone cannot pair the two recordings, since the devices run separate clocks and the gaze trails the hand by a lag $\Delta_i$ that varies during the performance.
To compare them, \gazeloc{} converts each gaze ray into a gaze cursor $C_{t'} = G_{t'} + s\,\vec{d}_{t'}$, a point at a fixed distance $s$ along the ray.
While the user follows the hand, the cursor moves with it, so cursor and hand samples are positions that can be compared directly.
Dynamic time warping~\cite{sakoe1978dynamic} aligns such sequences by choosing the order-preserving pairing of cursor and hand samples that minimizes the summed distance between them.
It matches the ray at $t'_i$ to the hand position $P_{t_i}$ it was following, with $t'_i = t_i + \Delta_i$.
Each matched pair defines a \emph{gaze line} through $P_{t_i}$ along the direction $\vec{d}_{t'_i}$, and these lines $\mathcal{G}_L$ are the input to localization.

\shortsectionBf{Ray Intersection.}
A gaze line through a hand position runs back to the eyes that watched it, so when the user follows the hand faithfully, all gaze lines pass through one point, the user's position.
\gazeloc{} does not trust the gaze origin $G$ that the user's headset reports, since each gaze line passes through a hand position $A$'s headset measured, and only its direction comes from the user's headset.
The recovered position therefore comes from the geometry of the lines, not from where the user's headset places the start of its rays.
A drifted ray yields a line that misses the user's position, as Figure~\ref{fig:gazeloc} shows at $P_{t_4}$.
\gazeloc{} splits $\mathcal{G}_L$ into overlapping windows and estimates the position once per window, so a drift affects only a few estimates rather than the whole recording.
Within a window, noise keeps even faithful lines from meeting exactly, so \gazeloc{} computes their least-square intersection, the point that minimizes the summed squared distance to all lines~\cite{leastsquaresolution1, leastsquaresolution2}.
Because this fit weighs every line, drifted lines pull the point away.
\gazeloc{} therefore removes every line farther than a threshold $\epsilon$ from the current point and recomputes the intersection, repeating until all remaining lines lie within $\epsilon$.
The drifted lines are discarded, and the user is localized by the lines that agree.

\shortsectionBf{Aggregation and Acceptance.}
The windows yield a sequence of position estimates, and a window dominated by drifted lines can still land far from the rest.
A Z-score filter~\cite{iglewicz1993detect} discards estimates whose horizontal coordinates lie more than $n$ standard deviations from the mean, and the remaining estimates average into the recovered position.
Each response also names the designated position its device claims to occupy.
The claim is not trusted, since any device can claim any position, and it only tells $A$ which ground truth to compare against.
$A$ accepts the device only when the recovered position lies within a tolerance $\tau$ of that ground truth on the floor plane.
Comparing against the measured person rather than the region keeps $R$ from becoming a trusted zone, the weakness of schemes that trust a location~\cite{sluganovic2020tap}.
$\tau$ trades security against usability, since a loose tolerance lets a device pass as its neighbor and a tight one rejects legitimate users over residual noise.
Section~\ref{sec:eval} sets $\tau$ and the window and filter parameters empirically.
Each response is checked independently against its own claimed position, so the $k$ verifications run concurrently.

\subsection{Group Key Generation and Distribution}\label{sec:design:keygen}

After verification, $A$ holds a set of accepted devices, one at each designated position, and delivers the group key $K_g$ to them.

\shortsectionBf{Pairwise Secrets.}
When group user $B_i$'s device composes its response, it draws a fresh random secret $N_{s,i}$ from its platform's random number generator.
It sends $\{\mathcal{D}_{G,i}, N_{s,i}, p_i\}_{pk_A}$, its gaze data, $N_{s,i}$, and claimed position $p_i$ encrypted under the $pk_A$ it verified against the gesture (Section~\ref{sec:design:gesture}), where $\{x\}_k$ denotes $x$ encrypted under key $k$.
$A$ decrypts each response with $sk_A$, so $A$ and $B_i$ now share $N_{s,i}$, and no one else holds it, since it was sent only inside that ciphertext.
Gaze data serves only as evidence of position, not as key material, so the key's secrecy rests on $N_{s,i}$ alone.

\shortsectionBf{Key Delivery.}
For each accepted response, $A$ and $B_i$ derive the same pairwise key $K_{s,i} = \mathrm{KDF}(N_{s,i})$ with a key derivation function (KDF)~\cite{krawczyk2010cryptographic}, without exchanging any message.
$A$ then draws a fresh group key $K_g$ for the session.
To each accepted $B_i$, $A$ sends $\{K_g\}_{K_{s,i}}$ together with $\{m\}_{K_g}$ for a random message $m$.
$B_i$ recovers $K_g$ with $K_{s,i}$, then $m$ with $K_g$, and returns $m$ to $A$ to confirm that it holds $K_g$.
Devices that were not accepted receive nothing, and the deliveries run concurrently.

Each $N_{s,i}$ travels inside the response whose position \gazeloc{} verified, so $K_g$ reaches only the devices worn by the people at the designated positions.
The pairing thus ends with one key shared by exactly the group $A$ designated.

%% file: algorithms/gazeloc.tex
\begin{algorithm}[t]
  \footnotesize
  \caption{\gazeloc}
  \label{alg:gazeloc}
  \begin{algorithmic}[1]
    \Require{Hand trajectory $\mathcal{D}_H = \{(t_i, P_{t_i})\}_{i=1}^{N}$ from $A$'s hand tracking; gaze recording $\mathcal{D}_G = \{(t'_j, G_{t'_j}, \vec{d}_{t'_j})\}_{j=1}^{M}$ from a group user, with gaze origin $G$ and gaze direction $\vec{d}$; cutoff $\omega_c$; smoothing span $f_{MA}$; cursor distance $s$; window length $T_w$; slide $T_s$; distance threshold $\epsilon$; deviation multiple $n$.}
    \Ensure{Recovered position $\mathtt{LOC}$}
    \vspace{1mm}
    \Function{Gaze\_Loc}{$\mathcal{D}_H$, $\mathcal{D}_G$}
      \State \Call{Butterworth\_Lpf}{$\mathcal{D}_H$, $\omega_c$}; \Call{Butterworth\_Lpf}{$\mathcal{D}_G$, $\omega_c$}
      \State \Call{Moving\_Avg}{$\mathcal{D}_H$, $f_{MA}$}; \Call{Moving\_Avg}{$\mathcal{D}_G$, $f_{MA}$}
      \State $\mathcal{C} \leftarrow \{(t'_j, G_{t'_j} + s\,\vec{d}_{t'_j})\}_{j=1}^{M}$ \Comment{gaze cursors}
      \State $\mathcal{G}_L \leftarrow$ \Call{Dtw}{$\mathcal{D}_H$, $\mathcal{C}$} \Comment{matched pairs form the gaze lines $\mathcal{G}_L$}
      \State $\mathtt{LOC_S} \leftarrow \emptyset$
      \For{each window $w$ of length $T_w$ and slide $T_s$}
        \State $\mathtt{LOC_S} \leftarrow \mathtt{LOC_S} \cup{}$ \Call{Estimate\_Loc}{$\mathcal{G}_L[w]$, $\epsilon$}
      \EndFor
      \State $\mathtt{LOC_S} \leftarrow$ \Call{Zscore\_Filter}{$\mathtt{LOC_S}$, $n\sigma$} \Comment{discard estimates far from the mean}
      \State \Return \Call{Avg}{$\mathtt{LOC_S}$}
    \EndFunction
    \vspace{1mm}
    \Function{Estimate\_Loc}{$\mathcal{G}_L$, $\epsilon$}
      \State $\mathtt{LOC} \leftarrow$ least-square intersection of the lines in $\mathcal{G}_L$
      \State $\mathcal{S}_L \leftarrow$ lines of $\mathcal{G}_L$ within normal distance $\epsilon$ of $\mathtt{LOC}$
      \If{$\mathcal{S}_L \neq \mathcal{G}_L$}
        \State \Return \Call{Estimate\_Loc}{$\mathcal{S}_L$, $\epsilon$}
      \EndIf
      \State \Return $\mathtt{LOC}$
    \EndFunction
  \end{algorithmic}
\end{algorithm}

%% file: content/implementation.tex
\section{Implementation}\label{sec:impl}

We implement a complete prototype of \sysname{} on off-the-shelf hardware.
A single app, built with Unity 2021.3 and MRTK 2.8.2 for HoloLens~2 headsets running Windows Holographic OS, serves both roles.
On the initiator's device it renders the gesture point by point for the hand to trace and records all hand joint positions the device tracks, of which \gazeloc{} uses the middle fingertip.
On a group user's device it records the gaze data through the extended eye tracking API~\cite{extendedeyetracking}, sampled at 60\,fps, the device's frame rate.
The initiator's device creates the shared spatial anchor through the Azure Spatial Anchors service, and every group device locates the same anchor, which gives all devices the common coordinate frame that positions are reported and verified in~\cite{spatialanchors}.
\gazeloc{} and response verification run on a companion server acting for the initiator, implemented in Python 3.11 on macOS 14.2 with 8 cores and 8\,GB of RAM.
All devices communicate over the local wireless network, and every device verifies the messages it receives before acting on them.

%% file: content/evaluation.tex
\section{Evaluation}\label{sec:eval}
We evaluate \sysname{} on HoloLens~2 headsets with 32 participants.
A four-user group pairs end to end with 98.3\% success.
\gazeloc{}, the component that verifies each user's position, localizes users with a median error of 0.17\,m.
Across 14 pairs of users, pairing reaches 98.10\% average success.
With random hand gestures, success stays high at 95.4\%, so it holds beyond the selected gestures.
Simulated groups of up to 11 users pair in 10.79\,s at negligible battery and memory cost, and participants find \sysname{} easy to use.
Finally, \sysname{} rejects a co-located adversary in every attempt, and we formally verify its security.
We organize the results around the following research questions.

\begin{itemize}
    \item[\textbf{RQ1:}] How well does \sysname{} pair a whole group of users simultaneously, end to end?
    \item[\textbf{RQ2:}] How accurately does \gazeloc{} localize a user from the gaze recorded while following a gesture?
    \item[\textbf{RQ3:}] How successfully does \sysname{} pair users, with selected and with random gestures?
    \item[\textbf{RQ4:}] How does \sysname{} scale with group size, in pairing time and resource cost?
    \item[\textbf{RQ5:}] How usable do participants find \sysname{}?
    \item[\textbf{RQ6:}] Does \sysname{} withstand the attacks of the threat model (M1--M3)?
\end{itemize}
\begin{figure}[t]
  \centering
  \begin{subfigure}[b]{0.30\columnwidth}
    \centering
    \begin{tikzpicture}
      \node[anchor=south west, inner sep=0] (g) {\includegraphics[width=\linewidth]{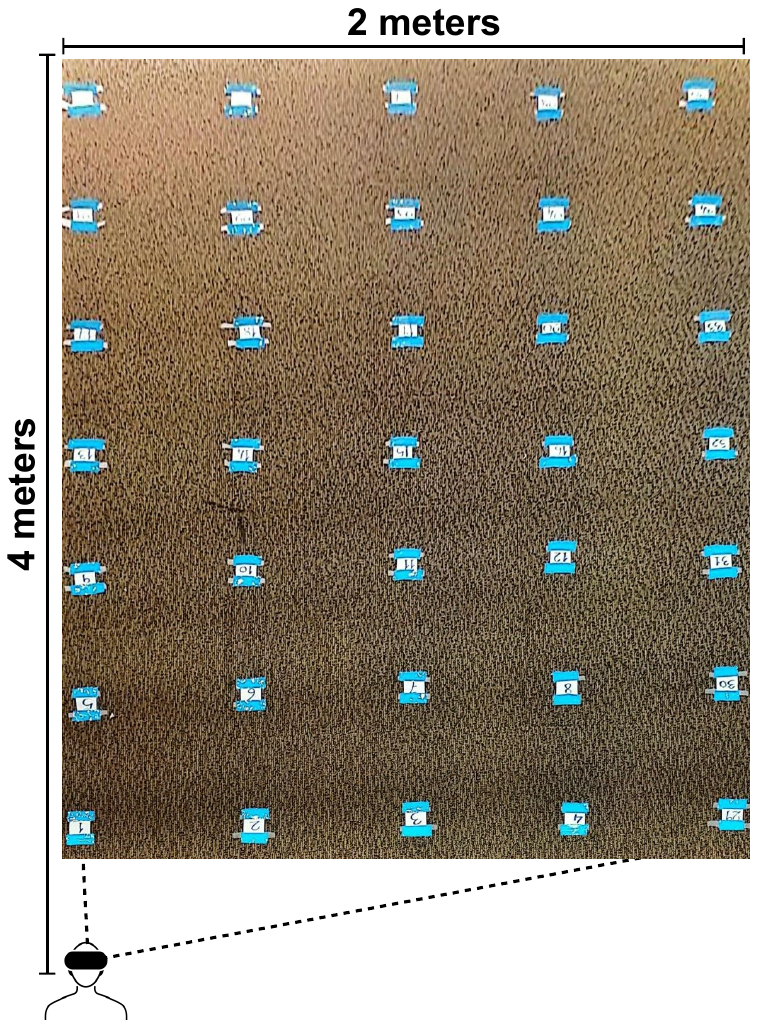}};
      \node[anchor=west, font=\tiny, inner sep=1pt] (dlab) at ([shift={(0.165\linewidth,0.164\linewidth)}]g.south west) {1\,m};
      \draw[->, line width=0.35pt] (dlab.west) -- ([shift={(0.115\linewidth,0.164\linewidth)}]g.south west);
    \end{tikzpicture}
    \caption{}
    \label{fig:eval:grid:top}
  \end{subfigure}
  \hfill
  \begin{subfigure}[b]{0.67\columnwidth}
    \centering
    \includegraphics[width=\linewidth]{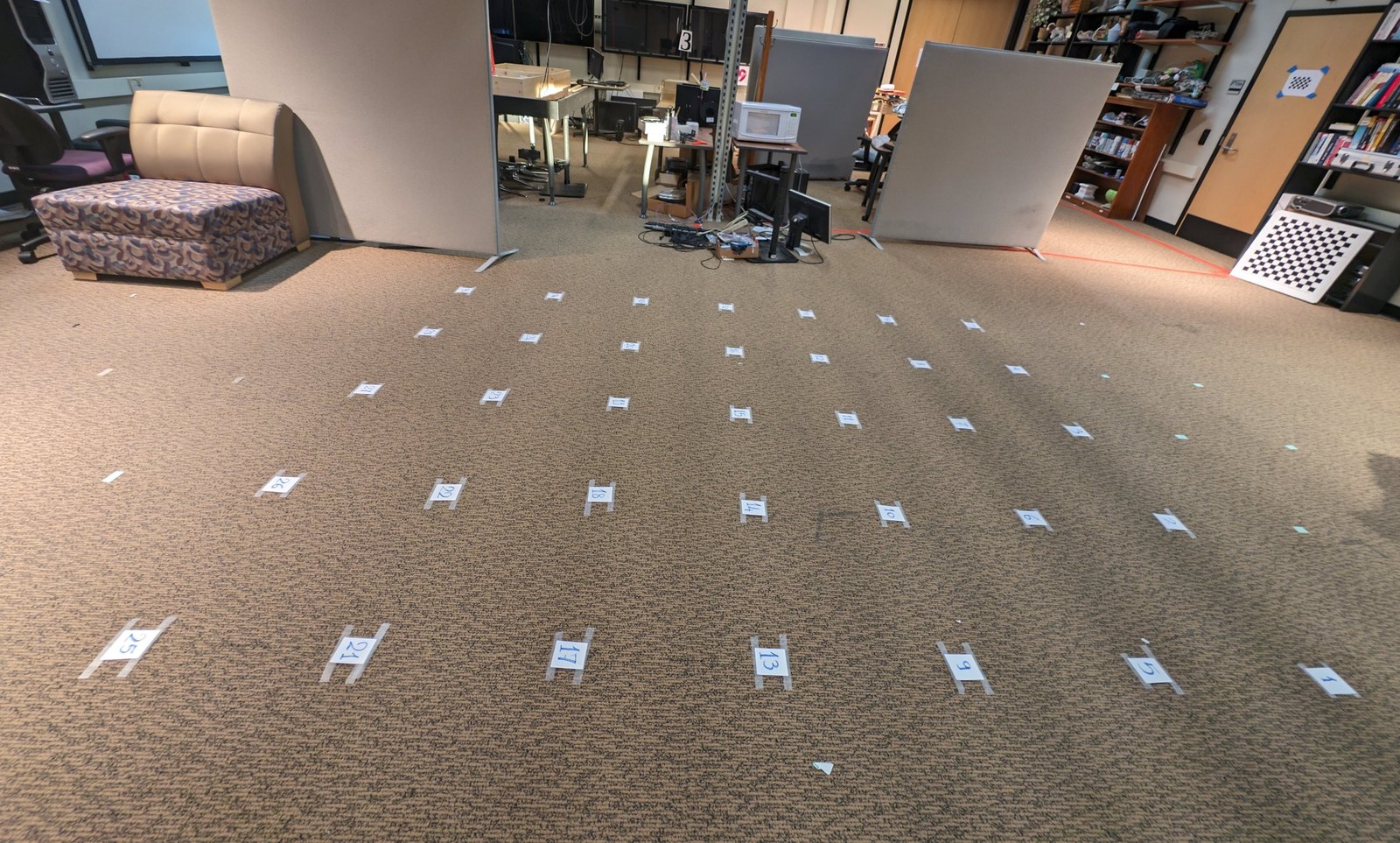}
    \caption{}
    \label{fig:eval:grid:room}
  \end{subfigure}
  \caption{Evaluation area. (a) A top view of the grid, 35 numbered standing positions at $0.5$\,m spacing; the initiator stands 1\,m from the nearest position. (b) A perspective view of the same area.}
  \label{fig:eval:grid}
\end{figure}

\subsection{Experimental Setup}\label{sec:eval:setup}
Each of the 32 participants wears a HoloLens~2 and receives 15 minutes of training on operating the device with hand gestures and voice commands and on interacting by gaze.
Our HoloLens~2 app records hand and gaze data, and a server runs \gazeloc{} and the other verifications.
The study takes place in a university lab, where a $4 \times 2$\,m area is divided into $7 \times 5$ standing positions spaced 0.5\,m apart (Figure~\ref{fig:eval:grid}).

\begin{figure}[t]
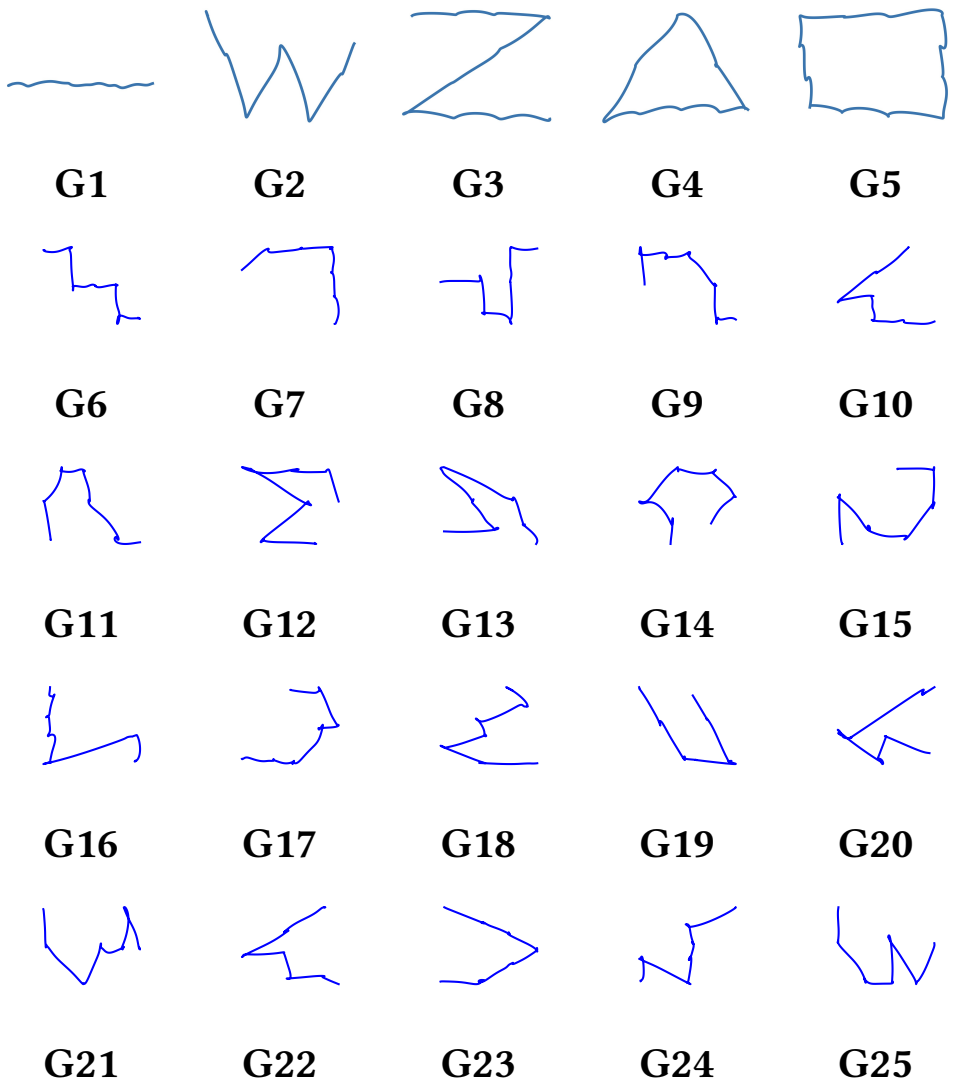

\centering
\foreach \g [count=\i] in {line, w, z, triangle, square}{%
  \begin{subfigure}{.155\columnwidth}
    \centering
    \includegraphics[width=0.8\linewidth]{figures/gestures/\g.pdf}
    \caption*{G\i}
  \end{subfigure}%
}\\[2pt]
\foreach \i in {1,...,20}{%
  \begin{subfigure}{.155\columnwidth}
    \centering
    \includegraphics[width=0.8\linewidth]{figures/random_gestures/\i.pdf}
    \caption*{G\the\numexpr\i+5\relax}
  \end{subfigure}%
  \ifnum\i=5\\[2pt]\fi\ifnum\i=10\\[2pt]\fi\ifnum\i=15\\[2pt]\fi
}
\caption{Hand gestures}
\label{fig:eval:gestures}
\end{figure}

The shared anchor sits at the initiator's position, and we report every position and distance in its frame.
The gesture grid appears 0.8\,m from the initiator, a distance a pilot study found comfortable.
The grid has $6 \times 7$ cells of 10\,cm, a size chosen in a pilot study that varied it from 2 to 20\,cm, since at 10\,cm gestures one row or column apart produce clearly distinct gaze data.
Group users stand at grid positions 1 to 4.5\,m from the initiator, and only designated participants are present in the area during a session.
We use 25 hand gestures of length 7 to 12, five selected ones (G1--G5) and 20 from our random generator (G6--G25), shown in Figure~\ref{fig:eval:gestures}.

\shortsectionBf{Metrics.}
A pairing sample succeeds when the position \gazeloc{} recovers lies within $\tau = 1$\,m of the ground truth.
Before the gesture begins, the initiator designates a region with fixed bounds relative to the shared anchor, and its headset detects the face of each person in the region, reads its depth, and stores the position in the anchor's frame as the ground truth.
This designation runs once and adds negligible computation, since the standard BlazeFace face detector~\cite{bazarevsky2019blazeface} finds all faces in a frame in about 5\,ms, measured over 240 detections with four headset-wearing participants in view.
Pairing time then runs from the moment the gesture appears on the initiator's display to the delivery of the group key.

\shortsectionBf{Ethics.}
An institutional review board approved the study, every participant gave informed consent and received \$20, and all collected data were anonymized (details in Appendix~\ref{sec:appendix:ethics}).

\subsection{End-to-End Group Pairing (RQ1)}\label{sec:eval:group}
\begin{figure}[t]
\centering
\begin{subfigure}{\columnwidth}
  \centering
  \includegraphics[width=0.8\columnwidth]{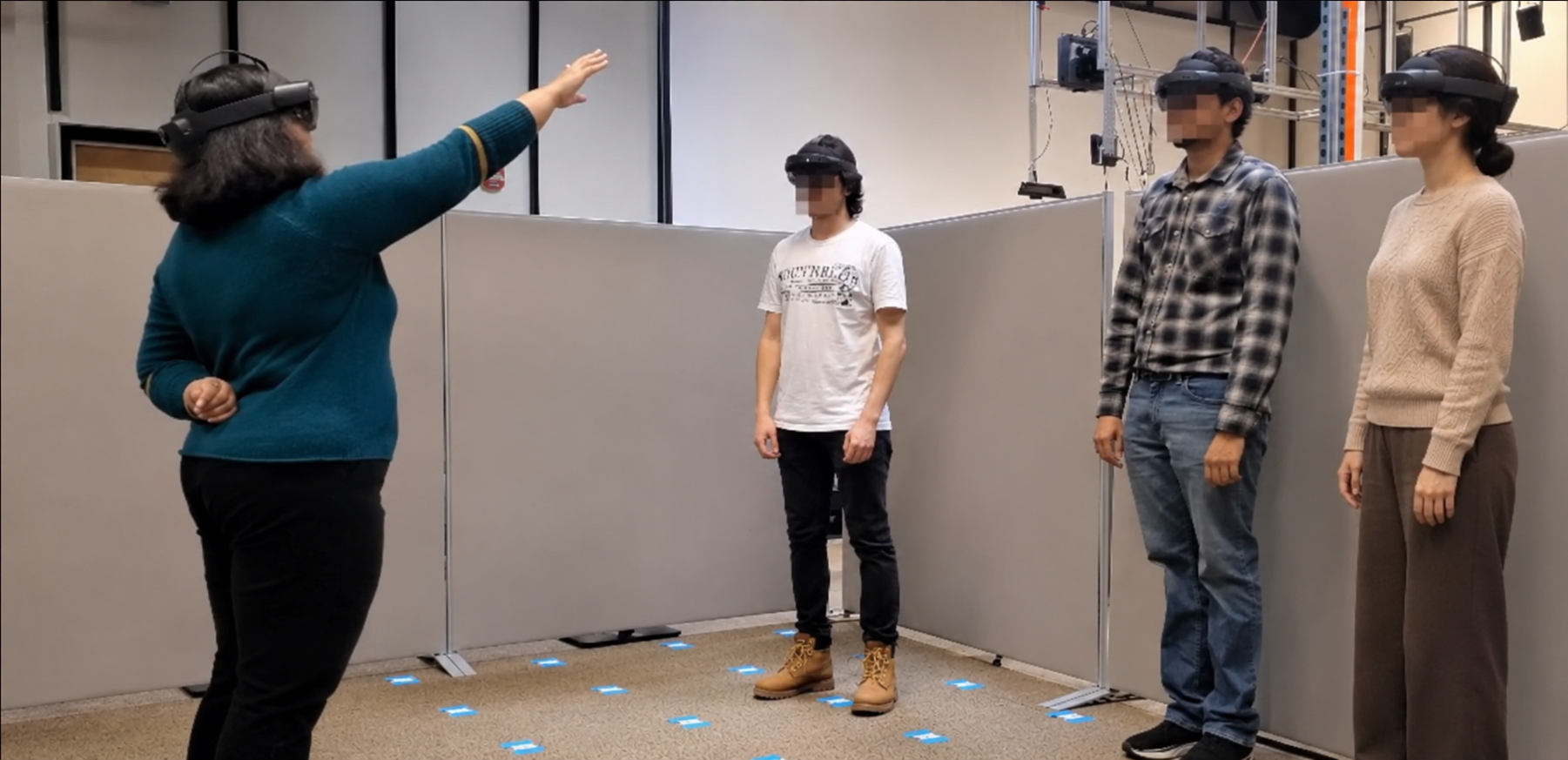}
  \caption{Pairing session}
  \label{fig:eval:photo:scene}
\end{subfigure}\\[2pt]
\begin{subfigure}{.4\columnwidth}
  \centering
  \includegraphics[height=27mm]{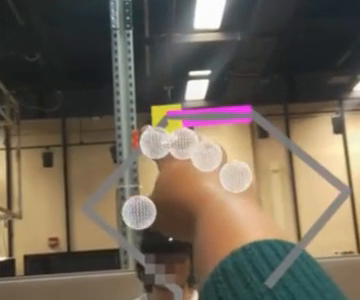}
  \caption{Initiator's view}
  \label{fig:eval:photo:init}
\end{subfigure}
\hspace{6pt}
\begin{subfigure}{.4\columnwidth}
  \centering
  \includegraphics[height=27mm]{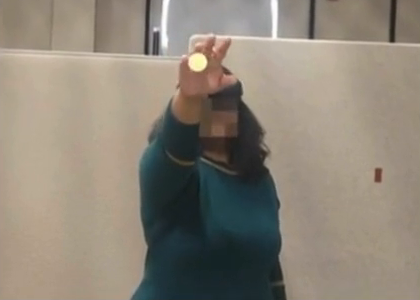}
  \caption{Group user's view}
  \label{fig:eval:photo:follow}
\end{subfigure}
\caption{Group pairing in deployment. (a) Three users follow the initiator's gesture with their eyes. (b) The initiator's headset shows the next gesture point. (c) A group user's gaze cursor tracks the hand.}
\label{fig:eval:photo}
\end{figure}

\begin{figure}[t]
    \centering
    \includegraphics[width=0.8\columnwidth]{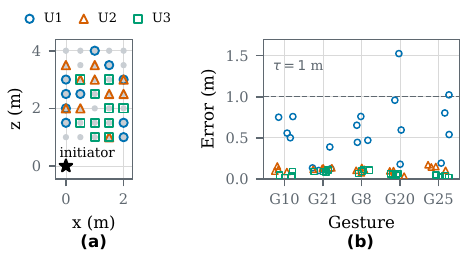}
    \caption{Group pairing results. (a) User positions over the ten runs, with the initiator. (b) Each sample's error by gesture; the dashed line marks $\tau$.}
    \label{fig:eval:group}
\end{figure}

We evaluate end-to-end pairing with a group of four users (Figure~\ref{fig:eval:photo}).
The initiator designated three group users, who followed the initiator's hand with their eyes at the same time.
The group paired with five random gestures of length seven (G8, G10, G20, G21, and G25), two runs each, and before every run each group user moved to a new random grid position.
\gazeloc{} localizes each group user twice per run, from two stretches of the same gaze recording, giving 20 samples per user and 60 in total.
The 30 positions cover the evaluation area, 1.4 to 4.1\,m from the initiator with a mean of 2.7\,m (Figure~\ref{fig:eval:group}a), and all three users respond in the same pairing, so verification and key delivery run under concurrent load.

\shortsectionBf{Pairing Accuracy.}
The group pairs on 98.3\% of samples (59 of 60), with a median error of 0.12\,m and a mean of 0.25\,m (Figure~\ref{fig:eval:group}b).
Two users pass all 20 samples, with median errors of 0.12\,m (U2) and 0.07\,m (U3), while U1's gaze is noisier, with a median of 0.55\,m and the single miss, at 1.5\,m on G20.
Per-gesture mean errors stay between 0.14 and 0.32\,m, so the error depends on the user's eye tracking more than on the gesture.
Three quarters of the recovered positions lie within 0.2\,m of the ground truth, well inside $\tau$.

\shortsectionBf{Pairing Time.}
Pairing takes 10.73\,s on average.
The display shows one gesture point per second and the hand moves between points, so the seven-point gesture takes about 10\,s.
Verifying the three responses in parallel adds 0.73\,s, the 0.55\,s processing cap plus relay and network delay.
Each response is checked independently against its own claimed position, so adding users does not slow any user's verification.
\sysname{} thus pairs a whole group in a single gesture, with high accuracy and little added time.

\subsection{\gazeloc{} Accuracy (RQ2)}\label{sec:eval:gazeloc}

\begin{figure}[t]
    \centering
    \includegraphics[width=0.8\columnwidth]{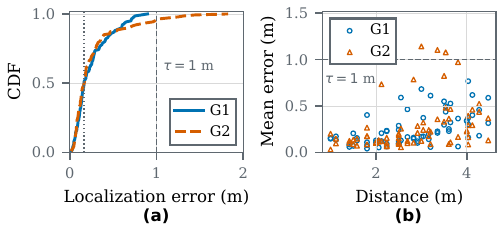}
    \caption{\gazeloc{} accuracy. (a) Error CDF; the dotted line marks the median and the dashed line $\tau$. (b) Mean error per position by distance between the users.}
    \label{fig:eval:loc}
\end{figure}
We evaluate how accurately \gazeloc{} localizes a user at different distances from the initiator.
Two participants alternated between the initiator and group-user roles.
As the group user, each followed G1 and G2 at all 35 grid positions, giving $2 \times 2 \times 35 = 140$ trials.
As in the group pairing, \gazeloc{} localizes the user twice per trial, so the 140 trials yield 280 samples.
A sample's error is the Euclidean distance between the recovered and ground-truth positions.

\shortsectionBf{Localization Error.}
The median error is 0.17\,m, about a third of the 0.5\,m grid spacing, and the worst sample errs by 1.83\,m (Figure~\ref{fig:eval:loc}a).
The error grows with the distance between the users, since a small error in gaze direction moves the estimate farther when the user stands farther away (Figure~\ref{fig:eval:loc}b).
Even so, the mean error per position is at most 0.77\,m for G1, and for G2 it exceeds $\tau$ at only three positions of one participant, 3.0 to 3.5\,m away, with the worst at 1.14\,m.

\shortsectionBf{Choosing $\tau$.}
The threshold $\tau$ trades security against tolerance for gaze noise, since a larger $\tau$ accepts noisier gaze but also lets an impersonator pass from farther away.
The CDF gives the fraction of samples accepted at each $\tau$, rising from 86.8\% at 0.5\,m to 97.5\% at 1\,m, 99.3\% at 1.4\,m, and 100\% at 1.83\,m.
We set $\tau = 1$\,m, which accepts 97.5\% of samples while keeping the spacing users need in practice small.
The 0.5\,m grid spacing lets us evaluate \gazeloc{} at many positions and see how far apart users must stand to be told apart, and it does not limit the choice of $\tau$.

\subsection{Pairing Success (RQ3)}\label{sec:eval:e2e}
Following a hand with the eyes is noisy, and the noise varies across users.
We therefore evaluate pairing across different pairs of users and gestures in two experiments.
In both, one participant performs the gestures and the other follows them, and the two then swap roles, forming a new pair.
\gazeloc{} again localizes the group user twice per trial, giving two samples.
In the first experiment, 14 pairs perform the five selected gestures (G1--G5), and the group user stands at three random grid positions per gesture, giving 30 samples per pair and 420 in total.
In the second, to rule out bias from the selected gestures, 12 pairs perform five of the random gestures (G6--G25) at two random positions per gesture, giving 20 samples per pair and 240 in total.

\begin{figure}[t]
    \centering
    \includegraphics[width=0.8\columnwidth]{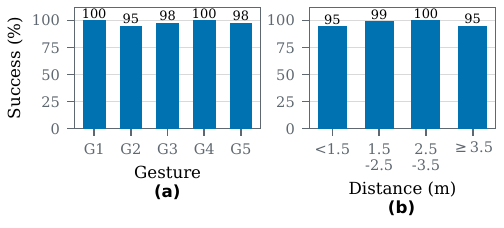}
    \caption{Pairing success (a) per selected gesture and (b) by the distance between the users.}
    \label{fig:eval:gestdist}
\end{figure}
\shortsectionBf{Pairing Success with Selected Gestures.}
\sysname{} pairs 98.10\% of samples (412 of 420).
As in the localization experiment, success rises with $\tau$, from 81.7\% at 0.5\,m to 100\% at 1.4\,m, so $\tau = 1$\,m also suits different users.
Per gesture, G1 and G4 pair every sample, G3 and G5 pair 97.6\%, and G2 pairs 95.2\%, so success stays high for simple and complex shapes alike (Figure~\ref{fig:eval:gestdist}a).
By the distance between the users, success is 94.6\% within 1.5\,m, 99.2\% from 1.5 to 2.5\,m, 100\% from 2.5 to 3.5\,m, and 95.2\% beyond 3.5\,m, so accuracy holds across the whole area (Figure~\ref{fig:eval:gestdist}b).

\begin{figure}[t]
    \centering
    \includegraphics[width=0.8\columnwidth]{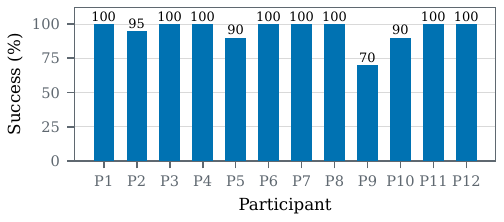}
    \caption{Success rate for each participant using random hand gestures.}
    \label{fig:eval:rand}
\end{figure}
\shortsectionBf{Pairing Success with Random Gestures.}
With random gestures, \sysname{} achieves high pairing accuracy, 95.4\% of samples (229 of 240).
Eight of the 12 participants pair every sample, and the other four pair 95\%, 90\%, 90\%, and 70\% (Figure~\ref{fig:eval:rand}).
P9's lower rate comes from positions 2.5 to 4\,m away, where small gaze errors grow into larger position errors.
Successful pairing therefore does not depend on a particular choice of gestures.

\begin{figure}[t]
\centering
\begin{subfigure}{.35\columnwidth}
  \centering
  \includegraphics[width=0.9\linewidth]{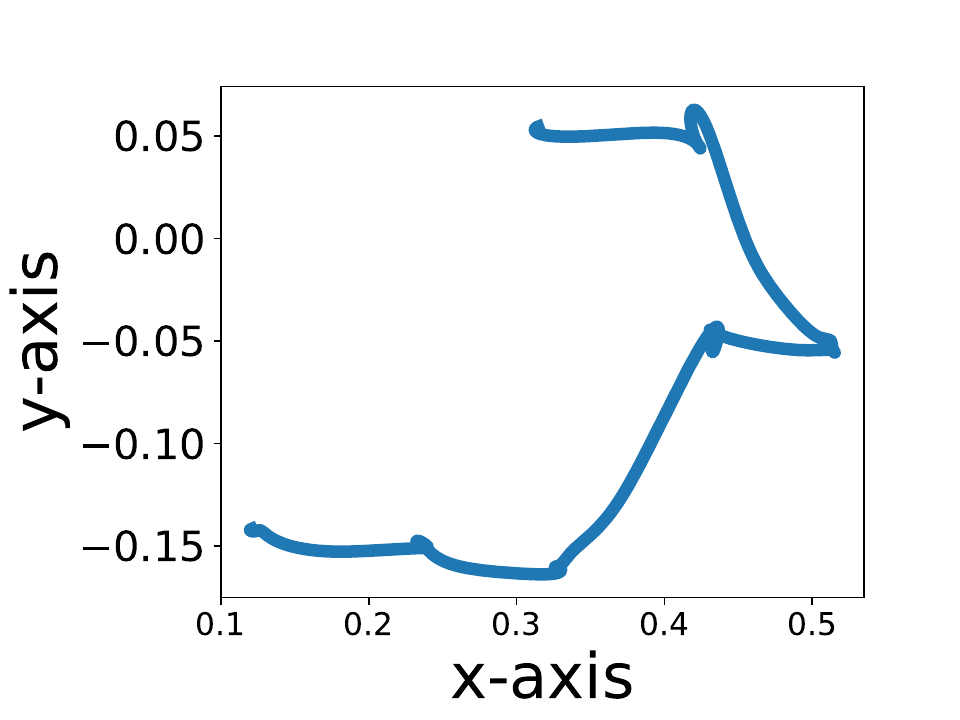}
  \caption{Hand}
  \label{fig:eval:hand}
\end{subfigure}
\begin{subfigure}{.35\columnwidth}
  \centering
  \includegraphics[width=0.9\linewidth]{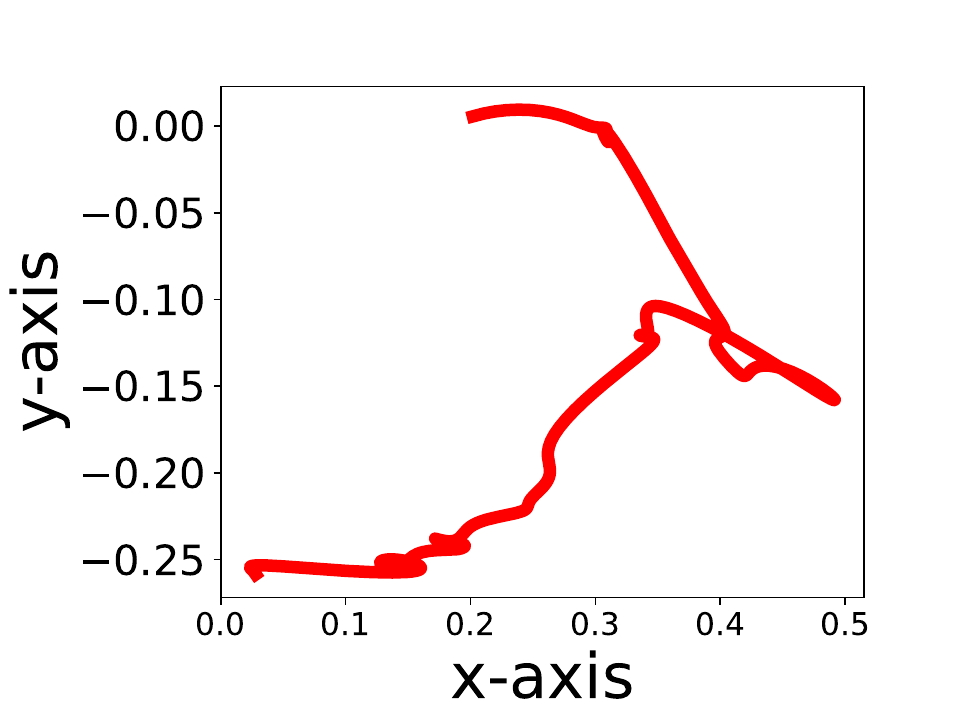}
  \caption{Gaze}
  \label{fig:eval:eye}
\end{subfigure}
\caption{A random gesture's hand trace and the gaze trace that followed it.}
\label{fig:eval:trace}
\end{figure}
\shortsectionBf{Hand and Gaze Correlation with Random Gestures.}
Figure~\ref{fig:eval:trace} shows an example hand trace of a random gesture, which the follower sees for the first time as it is drawn, and the gaze trace that followed it.
Across all 120 trials, the time-aligned hand and gaze series correlate with median Pearson coefficients~\cite{pearson1895note} of 0.83 and 0.87 along the horizontal and vertical axes of the gesture plane, while the depth axis shows almost no correlation, as expected for a planar gesture.
This high correlation shows that users can track gestures they have never seen, letting \sysname{} use a fresh random gesture in every pairing.

\shortsectionBf{Random Gesture Recovery.}
Each group user must also recover the random gesture from its camera view to check it against the initiator's announcement.
The hand is detected in each frame~\cite{mediapipe}, the fingertip is mapped to the nearest grid cell, and the most frequent cell of each second becomes one gesture point.
Every gesture in our recordings, covering all 20 random gestures at varying distances, is recovered correctly.
Hand detection takes about 7\,ms per frame on the server, under the 33\,ms between frames at 30\,fps, so every frame is already processed when the initiator finishes the gesture.
Identifying the gesture's cells then takes under 5\,ms, so recovery does not delay the pairing.

\sysname{} can therefore pair with a fresh random gesture every time, with high accuracy.

\begin{figure}[t]
    \centering
    \includegraphics[width=0.8\columnwidth]{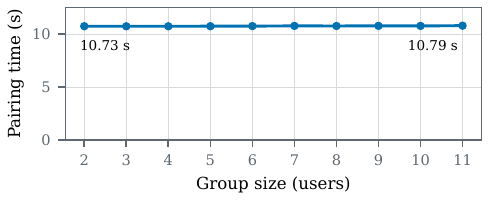}
    \caption{Simulated pairing time by group size.}
    \label{fig:eval:scal}
\end{figure}

\subsection{Scalability (RQ4)}\label{sec:eval:scale}
We evaluate how pairing time and the initiator's resource use grow with group size, and whether many users can see the gesture without blocking each other.

\shortsectionBf{Pairing Time with Group Size.}
Beyond the four-user experiment, we simulate groups of 2 to 11 users, with clients that replay recorded pairings in parallel to the initiator's headset, which relays each response to the \gazeloc{} server, and we run each group size ten times.
The gesture, performed once for all users, takes at most 10\,s.
The network delay between the users and the initiator's headset averages 0.05\,s for two users and 0.11\,s for 11, the transfer to the \gazeloc{} server takes 0.13\,s, and \gazeloc{} caps its processing at 0.55\,s with an efficient DTW implementation~\cite{meert_2022_7158824}.
Pairing thus takes 10.73\,s for two users and 10.79\,s for 11, an increase of only 0.06\,s (Figure~\ref{fig:eval:scal}).
For comparison, GazePair takes 9.02\,s for two users and 12.58\,s for three~\cite{corbett2023gazepair}, since every participant enters the key by gaze and pairing completes only when the last one finishes.
In \sysname{}, the gesture ends for everyone at the same time, so only the network delay grows with the group.

\shortsectionBf{Resource Cost.}
We log the initiator's battery while it serves the replay clients.
Serving one client causes no measurable drop, and serving ten clients in parallel for 50 pairing rounds drains 42\,mWh of the 4153\,mWh battery, about 1\%, at an average of 295.3\,mW.
The application's memory usage stays below 232\,MB throughout.

\shortsectionBf{Occlusion Feasibility.}
Each group user needs a clear line of sight to the initiator's hand.
We therefore check whether 10 users can stand on the grid without blocking each other.
Since positions left and right of the initiator are symmetric, our $4 \times 2$\,m$^2$ evaluation area extends to a $4 \times 4$\,m$^2$ area with $7 \times 9$ grid positions.
Every position lies on one of 41 lines of sight from the hand, and the position nearest the hand on each line can never be blocked.
These 41 positions alone allow $\binom{41}{10}$ arrangements of 10 users, and farther positions add more when the positions in front of them stay empty (Appendix Figure~\ref{fig:occlusion}).
\sysname{} can therefore serve large groups without occlusion.
\subsection{Usability (RQ5)}\label{sec:eval:usability}
We evaluate whether users find \sysname{} easy to use.
At the end of the study, each participant completes a short paper survey (Figure~\ref{fig:eval:survey}).
It contains three questions rated from 1 to 5 and one open-ended question.

\begin{figure}[t]
\centering
\fbox{\begin{minipage}{0.94\columnwidth}\small
\emph{Please evaluate only your experience with performing the hand and eye gestures.}
\begin{enumerate}[leftmargin=5mm,itemsep=1pt]
    \item On a scale of 1--5, how would you rate your experience with a single pairing experiment? (1 = strongly dislike, 5 = extremely like)
    \item On a scale of 1--5, how difficult or easy was it to perform the hand gesture? (1 = very difficult, 5 = very easy)
    \item On a scale of 1--5, how difficult or easy was it to perform the required eye movements? (1 = very difficult, 5 = very easy)
    \item Do you have any comments or suggestions regarding your experience performing the hand and eye gestures?
\end{enumerate}
\end{minipage}}
\caption{The post-study survey.}
\label{fig:eval:survey}
\end{figure}
Participants like the pairing experience, rating it 4.25 on average ($\mathtt{std}=0.89$).
They also find both tasks easy, rating eye tracking 4.33 ($\mathtt{std}=0.87$) and the hand gesture 4.64 ($\mathtt{std}=0.73$).
Random gestures do not make the hand gesture harder, since participants rate it 4.67 with random gestures and 4.6 with selected ones.

In the open-ended question, seven participants shared feedback.
Three found the system easy to follow and use, and two suggested general improvements to the HoloLens.
The other two asked for interface changes, such as an adjustable grid position and smoother hand motion.
A deployment could adopt these directly, for example by letting users adjust the grid position.
Overall, participants find \sysname{} easy to use.

\subsection{Security Analysis (RQ6)}\label{sec:eval:security}
We evaluate whether \sysname{} resists eavesdropping, replay, and impersonation (M1--M3) by an adversary that watches the gesture and controls the network at the same time, so no step of the pairing relies on a channel hidden from it.
We verify the protocol formally against all three attacks and test impersonation further with staged attacks.

\subsubsection{Formal Verification}
We model the protocol in ProVerif~\cite{blanchet2012automatic}, a symbolic verifier that searches for attacks by an adversary with full control of the network.
For each pairing, the initiator $A$ draws a fresh random gesture $H$ and a fresh session key pair, with public key $pk_A$ and secret key $sk_A$, and signs $H$ with $sk_A$, written $\mathrm{Sig}_{sk_A}(H)$.
Each group user $B_i$ contributes its gaze recording $\mathcal{D}_{G,i}$, a fresh secret $N_{s,i}$, and its claimed position $p_i$.
$A$ delivers the group key $K_g$ under a key $K_{s,i}$ that a key derivation function ($\mathrm{KDF}$) computes from $N_{s,i}$, and $\{x\}_k$ denotes $x$ encrypted under key $k$.
The model follows the protocol's messages, where $\rightsquigarrow$ marks the visual channel.
\begin{align*}
(1)\;& A \to *: && pk_A,\ \mathrm{Sig}_{sk_A}(H)\\
(2)\;& A \rightsquigarrow *: && \text{performs } H\\
(3)\;& B_i \to A: && \{\mathcal{D}_{G,i},\ N_{s,i},\ p_i\}_{pk_A}\\
(4)\;& A \to B_i: && \{K_g\}_{K_{s,i}},\quad K_{s,i} = \mathrm{KDF}(N_{s,i})
\end{align*}
$A$ sends message (1) before performing $H$, and accepts a response (3) only when its gaze follows $H$ and \gazeloc{} places the user within $\tau$ of the ground truth measured at $p_i$, before sending message (4).
As in our threat model, the adversary controls the network and can also follow the gesture with its own headset, whose gaze comes from its own eye-tracking sensor.

We state one property per attack as a ProVerif query, where $N_s$ stands for any group user's $N_{s,i}$.
\begin{align*}
\text{M1:}\;& \neg\,\mathsf{attacker}(K_g) \;\wedge\; \neg\,\mathsf{attacker}(N_s)\\
\text{M2:}\;& \mathsf{inj\text{-}event}(\mathsf{Accept}_A(N_s)) \Rightarrow \mathsf{inj\text{-}event}(\mathsf{Send}_{B}(N_s))\\
\text{M3:}\;& \mathsf{event}(\mathsf{Complete}_{B}(K_g)) \Rightarrow \mathsf{event}(\mathsf{Start}_A(K_g))
\end{align*}
Here, $\mathsf{attacker}(x)$ holds when the adversary can derive $x$ from what it observes and computes.
An event marks a step in a party's run.
$\mathsf{Start}_A(K_g)$ marks $A$ creating $K_g$, and $\mathsf{Complete}_B(K_g)$ marks a group user recovering $K_g$ from message (4).
$\mathsf{Send}_B(N_s)$ marks a group user sending message (3), and $\mathsf{Accept}_A(N_s)$ marks $A$ accepting it.
A query $e_1 \Rightarrow e_2$ requires that whenever $e_1$ occurs, $e_2$ occurred before it, and the injective form ($\mathsf{inj\text{-}event}$) further requires each $e_2$ to match at most one $e_1$.

Query M1 thus states that the adversary never learns $K_g$ or any $N_s$, query M2 that $A$ accepts each response at most once and only if a group user sent it in the current pairing, and query M3 that a group user completes the pairing only with a key the genuine $A$ created.
Query M1 also covers an adversary that poses as a group user, since an accepted impostor would receive $K_g$.
ProVerif proves all three queries, and an ablation that removes one defense at a time breaks each targeted query with a concrete attack trace (Table~\ref{tab:eval:proverif}, details in Appendix~\ref{sec:appendix:proverif}).

\begin{table}[t]
  \centering
  \caption{Defenses, their queries, and the attacks ProVerif finds without them.}
  \label{tab:eval:proverif}
  \small
  \begin{tabularx}{\columnwidth}{@{}l>{\raggedright\arraybackslash}Xl>{\raggedright\arraybackslash}X@{}}
    \toprule
    Attack & Defense & Query & Without the defense \\
    \midrule
    M1 & Encrypted response (3) & M1 ($N_s$) & $N_s$ read off the network \\
    M2 & Fresh $H$ per pairing (1) & M2 & Old response accepted again \\
    M3 (as $A$) & Signature over $H$ (1) & M3 & $M$'s key accepted \\
    M3 (as $B_i$) & Position check (4) & M1 ($K_g$) & $M$ receives $K_g$ \\
    \bottomrule
  \end{tabularx}
\end{table}

\shortsectionBf{M1: Eavesdropping.}
Watching the participants gives the adversary only $H$ and their positions, which are public by design.
Capturing messages (3) and (4) does not help, since without $sk_A$ the adversary cannot open (3) to learn $N_{s,i}$ or the gaze data, and without $N_{s,i}$ it cannot derive $K_{s,i}$ to open (4).

\shortsectionBf{M2: Replay.}
The adversary can resend any response it recorded, its own or a group user's.
Each pairing, however, uses a fresh $H$ and a fresh $pk_A$, so a recorded response follows an old gesture under an old key, and $A$ rejects it.
Even if $A$ accepted it, $A$ would send $K_g$ under the $K_{s,i}$ derived from that response's $N_{s,i}$, which the adversary never learned, so it still cannot open message (4).

\shortsectionBf{M3: Impersonation.}
To pose as the initiator, the adversary must send message (1) with its own key, as a new message or by replacing $pk_A$ in transit.
Message (1) carries a signature over $H$ before $H$ is performed, which only the device that drew $H$ can produce, so the group users accept only $pk_A$.
To pose as $B_i$, the adversary follows $H$ with its own headset and sends message (3) for $p_i$, but \gazeloc{} places its gaze where it stands, so the check fails and it receives no $K_g$.
A person in the middle needs both sides to trust it, and the group users trust only $pk_A$, so posing as $B_i$ towards $A$ alone only makes the adversary an extra member, which the position check rejects.
The staged attacks below test this check on real gaze data.

\begin{figure}[t]
    \centering
    \includegraphics[width=0.7\columnwidth]{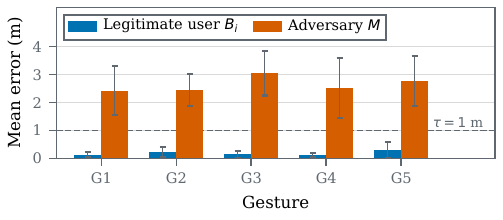}
    \caption{Mean error per gesture for the legitimate user $B_i$ and the adversary $M$ claiming $B_i$'s position.}
    \label{fig:eval:adv}
\end{figure}
\begin{table}[t]
  \centering
  \caption{Staged impersonation attacks by the distance $d$ between $M$ and $B_i$.}
  \label{tab:eval:adv}
  \small
  \begin{tabular}{@{}rcc@{}}
    \toprule
    $d$ (m) & $M$ accepted & $B_i$ accepted \\
    \midrule
    2.0 & 0/30 & 29/30 \\
    2.5 & 0/28 & 28/28 \\
    3.0 & 0/32 & 32/32 \\
    3.5 & 0/14 & 14/14 \\
    4.0 & 0/32 & 32/32 \\
    \midrule
    All & 0/136 & 135/136 \\
    \bottomrule
  \end{tabular}
\end{table}
\subsubsection{Staged Impersonation Attacks}
We stage the attack in which the adversary poses as a group user, with real headsets.
In three sessions of three participants, one performs the five selected gestures as $A$, one is the legitimate group user $B_i$ at a designated position, and one is $M$ elsewhere in the room.
$M$ follows $H$ with its own headset in real time, at a distance $d \in \{2, 2.5, 3, 3.5, 4\}$\,m from $B_i$, and sends message (3) with its own gaze recording while claiming $p_i$, which \gazeloc{} scores exactly as it scores $B_i$'s.
The sessions give 136 adversary samples, each paired with a legitimate sample from the same trial.

No adversary sample passes at any distance, while 99.26\% of the legitimate samples pass, close to the overall pairing success (Table~\ref{tab:eval:adv}).
The mean error stays between 0.12 and 0.29\,m for $B_i$ across the five gestures, while $M$'s mean error is at least 2.42\,m for every gesture, more than twice $\tau$ (Figure~\ref{fig:eval:adv}), since $M$'s rays recover $M$'s position rather than $B_i$'s.

\sysname{} therefore resists eavesdropping, replay, and impersonation by a co-located adversary with its own headset that watches the gesture and controls the network, and the ablation shows that each of its defenses is necessary.

%% file: content/discussion.tex
\section{Discussion and Limitations}\label{sec:discussion}
\shortsectionBf{Physical and Device Attacks.}
\sysname{} links each device on the network to the user who wears it, and resists eavesdropping, replay, and impersonation by a co-located adversary that holds both the out-of-band channel and the network.
Our staged attacks rejected every adversary attempt at 2 to 4\,m from the legitimate user, while group users kept a high success rate.
An adversary within $\tau$ of a group user's position could pass the check, but the people pairing would see it next to that user, as would the initiator's camera that designates the region.
An adversary that compromises a group user's headset could obtain the key, but it would first have to defeat the secure boot and hardware-backed integrity that headsets such as HoloLens~2 enforce~\cite{hololens2security}.
An adversary that injects crafted signals into a group user's headset sensors could alter the gaze data it reports~\cite{tu2018injected}, but it would need specialized equipment aimed at that headset throughout the pairing.

\shortsectionBf{Sensor Data Attestation.}
An adversary could also run its own software and submit gaze that its eye-tracking sensor never captured, such as rays computed from a group user's position to the initiator's hand, which it tracks with a camera in the room or remotely.
Attestation built into the devices can rule this out by proving that each response carries gaze from the headset's own eye-tracking sensor.
Commercial headsets already attest that the device or app is unmodified~\cite{hololens2security, appleattestation, questattestation}.
Extending this attestation to the gaze data itself, as trusted sensing systems do for other sensors~\cite{saroiu2010sensor, gilbert2011youprove, liu2024provcam}, would provide this proof.
With such attestation, every response carries gaze captured where its headset stands, and our staged attacks show that \sysname{} rejects every such response from an adversary.

Even without gaze attestation, \sysname{} still limits such an adversary.
A hand estimate that is off by a few centimeters shifts the computed rays about as much as a real eye tracker's noise, so the geometric check alone may accept them.
Since \sysname{} accepts only one device per measured position, the adversary's response would then compete with that of the user it imitates, and the adversary must also block that user's response, which leaves the user visibly unpaired.
How the eyes follow the hand offers further evidence.
Real eyes start to follow a moving target only after about 100\,ms of visual motion~\cite{lisberger2010visual} and correct the remaining lag with small catch-up saccades~\cite{debrouwer2002quantitative}, and such eye movement dynamics already separate live eyes from replicas in biometric systems~\cite{komogortsev2015attack}.
\gazeloc{} could check for these dynamics, and a random gesture with sudden turns and pauses would force the adversary to reproduce them live, whereas existing methods synthesize sensor data offline and capture only the general patterns of an activity, such as walking or reading~\cite{kwon2020imutube, lan2022eyesyn}.
Future work can extend \gazeloc{} with these checks and evaluate them against an adversary that fabricates gaze live.

\shortsectionBf{Generalizability and Deployment.}
Our prototype runs on Holo\-Lens~2, but \sysname{} requires only hand tracking and depth sensing on the initiator's headset, eye tracking on the group users' headsets, and a shared spatial anchor.
Samsung Galaxy XR and Apple Vision Pro provide hand tracking, eye tracking, and depth sensing~\cite{galaxyxr, visionpro}.
Meta Quest~3 provides hand tracking and depth sensing but lacks eye tracking, and can therefore serve only as the initiator.
Verification can run on any device the initiator trusts, such as a server, as in our prototype, or the initiator's own headset.

\shortsectionBf{Central Pairing Entity.}
\sysname{} relies on one initiator, which performs the gesture, verifies every group user, and distributes the group key.
This keeps the protocol simple and lets one gesture serve the whole group, but it makes the initiator a single point of failure.
An adversary that jams or floods the initiator's link can stop the pairing but cannot obtain the key, and any group member with hand tracking and depth sensing can then take over as initiator.
Future work could explore a distributed variant in which members verify one another across smaller subgroups, removing the single point of failure at the cost of more pairing rounds.

%% file: content/related_work.tex
\section{Related Work}
\label{sec:related}
\shortsectionBf{User Authentication in XR.}
XR headsets authenticate their wearer through physiological or behavioral traits, such as body and hand motion~\cite{pfeuffer2019behavioural, olade2020biomove, mustafa2018unsure}, eye movement~\cite{zhang2018continuous, zhu2023soundlock}, head movement~\cite{li2016whose}, and ear acoustics~\cite{gao2019earecho}.
OcuLock authenticates users through their visual system~\cite{luo2020oculock}, and GaitLock through their gait~\cite{shen2018gaitlock}.
These schemes verify who wears a headset to that headset.
They neither establish a key between headsets nor locate each headset in the shared space.
\sysname{} uses gaze differently, as evidence of where a user stands rather than of who the user is.

\shortsectionBf{Device Pairing.}
Devices that share no prior trust pair through an out-of-band channel~\cite{stajano2002security, balfanz2002talking}, such as a camera aimed at a displayed code~\cite{mccune2005seeing}, a shared shake~\cite{mayrhofer2009shake}, or a spoken checksum~\cite{ahmed2015checksum}.
On IoT devices, this channel is often a user action, such as a hand gesture near the device in Move2Auth~\cite{zhang2017proximity}, or taps and presses in rhythm in Tap2Pair and T2Pair~\cite{shen2019tap2pair, li2020t2pair}.
Each such action pairs two devices, so pairing $k$ group users with an initiator takes $k$ actions.
Context-based schemes pair co-located devices without user action, from shared ambient signals~\cite{mathur2011proximate, miettinen2014context, han2018you, fomichev2021fastzip}, and IoTCupid extends this to a group of heterogeneous devices~\cite{farrukh2023one}.
These schemes admit any device that senses the same context.

%% file: content/conclusion.tex
\section{Conclusion}\label{sec:conclusion}
We presented \sysname{}, a system that pairs a whole group of XR headsets at once by verifying each user's physical position from the gaze that follows a single public hand gesture.
On HoloLens~2, a group of four users pairs with 98.3\% success, pairing time barely grows with group size, and \sysname{} rejects every staged impersonation attempt, while ProVerif verifies its resistance to eavesdropping, replay, and impersonation.
This work shows that physical position, rather than a shared secret, can secure group pairing in the open, a step toward safe collaboration in shared XR spaces.

\section{Acknowledgments}\label{sec:acknowledgments}
This research was partially funded by the National Science Foundation (NSF) through grants CNS-2144645 and IIS-2229876.
The findings, conclusions, and recommendations presented in this paper are solely those of the authors and do not necessarily represent the views of the NSF.

%% file: content/appendix.tex
\appendix
\section{Appendix}\label{sec:appendix}

\subsection{Ethical Considerations}\label{sec:appendix:ethics}
An institutional review board (IRB) approved the study, and we recruited participants through internal Slack channels and mailing lists.
Interested individuals first completed an online screening questionnaire that excluded conditions that could make headset use uncomfortable, such as motion sickness, seizures, light sensitivity, and visual, vestibular, or mobility impairments, and 32 eligible individuals joined the study.
The study involved no deception, and participants learned the procedure before taking part.
Each participant signed a consent form covering the procedures, the potential risks and benefits, and participation alongside other participants, and could withdraw at any time without losing compensation.
Each pairing experiment took about two hours, and each participant received \$20, above the minimum hourly wage.
Two researchers stayed present through every session to monitor participants' well-being.
All collected data, including surveys and interaction logs, were anonymized.

\begin{figure}[H]
  \centering
  \includegraphics[width=0.95\columnwidth]{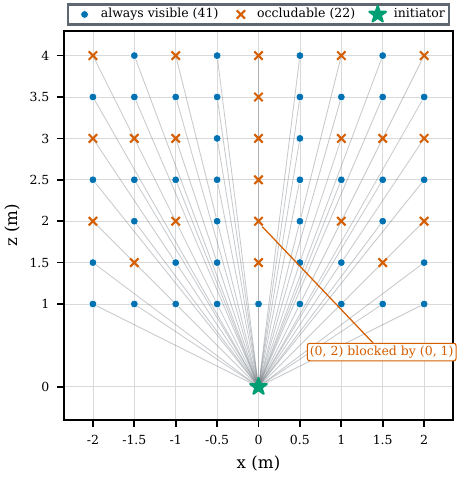}
  \caption{The extended $7 \times 9$ grid and its 41 lines of sight from the initiator's hand. A filled position can never be occluded, and a crossed one can.}
  \label{fig:occlusion}
\end{figure}
\subsection{Occlusion Feasibility}
\label{sec:occlusion}
We place the initiator's hand at the origin and write each grid position in half-meter units as an integer point $(a,b)$, with $-4 \le a \le 4$ and $2 \le b \le 8$, so that $x=a/2$ and $z=b/2$.
Treating the hand and users as points, one position can occlude another only if both lie on the same line of sight from the origin, which occurs exactly when they share the reduced direction $(a,b)/\gcd(|a|,b)$.
The 63 positions yield 41 distinct directions, and hence 41 lines of sight (Figure~\ref{fig:occlusion}).
Of these, 30 lines contain one position, six contain two, two contain three, two contain four, and the line $x=0$ contains seven.
The nearest position on each line is always visible, since no grid position lies between it and the hand, while each of the remaining $63-41=22$ positions can be occluded by a user occupying a nearer position on the same line.
These 41 positions alone allow $\binom{41}{10} \approx 1.1 \times 10^{9}$ arrangements of 10 users, and an occludable position can also be used whenever no user stands nearer on its line, so the true number is larger.

\subsection{Formal Model and Ablation}\label{sec:appendix:proverif}
We model the protocol of Section~\ref{sec:eval:security} in ProVerif 2.05, with an unbounded number of pairings, each between $A$ and one group user, since $A$ verifies and serves each group user independently.
Each pairing draws a fresh gesture $H$, a fresh session key pair $(pk_A, sk_A)$, and a fresh group key $K_g$.
The model splits each pairing into two phases, so that message (1) is announced before $H$ is performed, and announcements made after the performance begins are rejected.
$A$ accepts a response only when its gaze follows $H$ and the position recovered from it matches $p_i$, and it accepts one response per designated position in each pairing.
After delivering $K_g$, $A$ sends a fresh message under $K_g$, and an additional query checks that the adversary never learns it.
The adversary controls the network and can also follow the gesture with its own headset.
As in our threat model, the model represents gaze as a function of the position it is captured from and the gesture, combined with a private value the adversary cannot obtain, so the adversary can produce gaze only for its own position.

\shortsectionBf{Ablation.}
To show that each defense is needed, we remove one defense at a time and rerun all queries.
\begin{itemize}[leftmargin=*,itemsep=1pt]
  \item \emph{No position check.} $A$ accepts a response without checking its position. The adversary follows the gesture from its own position, claims $p_i$, and receives $K_g$.
  \item \emph{No signature.} $A$ announces $pk_A$ without $\mathrm{Sig}_{sk_A}(H)$. The group users accept the adversary's announcement and send it their $N_{s,i}$.
  \item \emph{No encryption.} Group users send message (3) unencrypted. The adversary reads $N_{s,i}$ from the network.
  \item \emph{Fixed gesture.} Every pairing uses the same $H$. The adversary resends a response recorded in an earlier pairing, and $A$ accepts it.
\end{itemize}
Table~\ref{tab:appendix:ablation} shows the results.
The full model satisfies every query, and each ablation breaks the query it targets, for which ProVerif reconstructs a concrete attack trace.

\begin{table}[t]
  \centering
  \caption{ProVerif results for the full model and each ablation. \cmark{} means the query holds, and \xmark{} means ProVerif finds an attack trace. Bold marks the query each ablation targets.}
  \label{tab:appendix:ablation}
  \small
  \begin{tabular}{@{}lccccc@{}}
    \toprule
    & \multicolumn{3}{c}{M1 (secrecy)} & M2 & M3 \\
    \cmidrule(lr){2-4}
    Model & $K_g$ & $N_s$ & Message & & \\
    \midrule
    Full model        & \cmark & \cmark & \cmark & \cmark & \cmark \\
    No position check & \textbf{\xmark} & \cmark & \xmark & \xmark & \cmark \\
    No signature      & \xmark & \xmark & \xmark & \xmark & \textbf{\xmark} \\
    No encryption     & \xmark & \textbf{\xmark} & \xmark & \xmark & \xmark \\
    Fixed gesture     & \xmark & \xmark & \xmark & \textbf{\xmark} & \xmark \\
    \bottomrule
  \end{tabular}
\end{table}

\shortsectionBf{Precision.}
We run ProVerif with its \texttt{preciseActions} setting, which makes its analysis more exact without changing the protocol.
Each run completes in under one second.

%% file: main.bbl

\begin{thebibliography}{83}


\ifx \showCODEN    \undefined \def \showCODEN     #1{\unskip}     \fi
\ifx \showISBNx    \undefined \def \showISBNx     #1{\unskip}     \fi
\ifx \showISBNxiii \undefined \def \showISBNxiii  #1{\unskip}     \fi
\ifx \showISSN     \undefined \def \showISSN      #1{\unskip}     \fi
\ifx \showLCCN     \undefined \def \showLCCN      #1{\unskip}     \fi
\ifx \shownote     \undefined \def \shownote      #1{#1}          \fi
\ifx \showarticletitle \undefined \def \showarticletitle #1{#1}   \fi
\ifx \showURL      \undefined \def \showURL       {\relax}        \fi
\providecommand\bibfield[2]{#2}
\providecommand\bibinfo[2]{#2}
\providecommand\natexlab[1]{#1}
\providecommand\showeprint[2][]{arXiv:#2}
\makeatletter
\@ifundefined{NAT@parse@date}{}{\let\NAT@parse@date@orig\NAT@parse@date}
\@ifundefined{NAT@parse@date}{}{\def\NAT@parse@date#1#2#3#4#5#6@@{\NAT@parse@date@orig#1#2#3#4#5#6@@\def\NAT@tempyear{0000}\def\NAT@tempexlab{{?}}\ifx\NAT@year\NAT@tempyear\ifx\NAT@exlab\NAT@tempexlab\def\NAT@date{[n.\,d.]}\else\edef\NAT@date{[n.\,d.]\NAT@exlab}\fi\fi}}
\makeatother

\bibitem[AdventHealth surgical team procedure with Apple Vision Pro(0000)]%
        {adventhealthsurgery}
AdventHealth surgical team procedure with Apple Vision Pro
\newblock \bibinfo{howpublished}{\url{https://www.adventhealth.com/news/surgical-team-adventhealth-performs-worlds-first-its-kind-procedure-using-apple-vision-pro-mixed}}.
\newblock
\newblock
\shownote{[Online; accessed 5-Nov-2026]}.


\bibitem[Ahmed et~al\mbox{.}(2015)]%
        {ahmed2015checksum}
\bibfield{author}{\bibinfo{person}{Imtiaj Ahmed}, \bibinfo{person}{Yina Ye}, \bibinfo{person}{Sourav Bhattacharya}, \bibinfo{person}{Nadarajah Asokan}, \bibinfo{person}{Giulio Jacucci}, \bibinfo{person}{Petteri Nurmi}, {and} \bibinfo{person}{Sasu Tarkoma}.} \bibinfo{year}{2015}\natexlab{}.
\newblock \showarticletitle{Checksum gestures: continuous gestures as an out-of-band channel for secure pairing}. In \bibinfo{booktitle}{\emph{ACM International Joint Conference on Pervasive and Ubiquitous Computing}}.
\newblock


\bibitem[Anduril awarded U.S. Army mixed reality contract(0000)]%
        {andurilivas}
Anduril awarded U.S. Army mixed reality contract
\newblock \bibinfo{howpublished}{\url{https://www.anduril.com/news/anduril-awarded-contract-to-redefine-the-future-of-mixed-reality}}.
\newblock
\newblock
\shownote{[Online; accessed 5-Nov-2026]}.


\bibitem[{Apple}(0000)]%
        {appleattestation}
\bibfield{author}{\bibinfo{person}{{Apple}}.}
\newblock \bibinfo{title}{Managed Device Attestation for {Apple} Devices}.
\newblock \bibinfo{howpublished}{Apple Platform Security, \url{https://support.apple.com/guide/security/sec8a37b4cb2/web}}.
\newblock
\newblock
\shownote{[Online; accessed 5-Nov-2026]}.


\bibitem[Apple Vision Pro(0000)]%
        {visionpro}
Apple Vision Pro
\newblock \bibinfo{howpublished}{\url{https://www.apple.com/apple-vision-pro/}}.
\newblock
\newblock
\shownote{[Online; accessed 5-Nov-2026]}.


\bibitem[Apple Vision Pro gestures and controls(0000)]%
        {visionproinput}
Apple Vision Pro gestures and controls
\newblock \bibinfo{howpublished}{\url{https://support.apple.com/guide/apple-vision-pro/basic-gestures-and-controls-tan1e2a29e00/visionos}}.
\newblock
\newblock
\shownote{[Online; accessed 5-Nov-2026]}.


\bibitem[Balfanz et~al\mbox{.}(2002)]%
        {balfanz2002talking}
\bibfield{author}{\bibinfo{person}{Dirk Balfanz}, \bibinfo{person}{Diana~K. Smetters}, \bibinfo{person}{Paul Stewart}, {and} \bibinfo{person}{H.~Chi Wong}.} \bibinfo{year}{2002}\natexlab{}.
\newblock \showarticletitle{Talking To Strangers: Authentication in Ad-Hoc Wireless Networks}. In \bibinfo{booktitle}{\emph{Network and Distributed System Security Symposium (NDSS)}}.
\newblock


\bibitem[Bazarevsky et~al\mbox{.}(2019)]%
        {bazarevsky2019blazeface}
\bibfield{author}{\bibinfo{person}{Valentin Bazarevsky}, \bibinfo{person}{Yury Kartynnik}, \bibinfo{person}{Andrey Vakunov}, \bibinfo{person}{Karthik Raveendran}, {and} \bibinfo{person}{Matthias Grundmann}.} \bibinfo{year}{2019}\natexlab{}.
\newblock \showarticletitle{BlazeFace: Sub-millisecond Neural Face Detection on Mobile GPUs}.
\newblock \bibinfo{journal}{\emph{arXiv preprint arXiv:1907.05047}}.
\newblock


\bibitem[Blanchet(2012)]%
        {blanchet2012automatic}
\bibfield{author}{\bibinfo{person}{Bruno Blanchet}.} \bibinfo{year}{2012}\natexlab{}.
\newblock \showarticletitle{Automatic Verification of Security Protocols in the Symbolic Model: the Verifier ProVerif}.
\newblock In \bibinfo{booktitle}{\emph{International School on Foundations of Security Analysis and Design}}. \bibinfo{publisher}{Springer}.
\newblock


\bibitem[Blischke et~al\mbox{.}(1961)]%
        {leastsquaresolution2}
\bibfield{author}{\bibinfo{person}{Wallace~R Blischke} {et~al\mbox{.}}} \bibinfo{year}{1961}\natexlab{}.
\newblock \showarticletitle{Least Squares Estimators of Two Intersecting Lines}.
\newblock


\bibitem[Campfire holographic design review on Meta Quest 3(0000)]%
        {campfire3d}
Campfire holographic design review on Meta Quest 3
\newblock \bibinfo{howpublished}{\url{https://develop3d.com/vr-ar-mr/campfire-design-review-meta-quest-3/}}.
\newblock
\newblock
\shownote{[Online; accessed 5-Nov-2026]}.


\bibitem[Cheng et~al\mbox{.}(2024)]%
        {cheng2024user}
\bibfield{author}{\bibinfo{person}{Kaiming Cheng}, \bibinfo{person}{Arkaprabha Bhattacharya}, \bibinfo{person}{Michelle Lin}, \bibinfo{person}{Jaewook Lee}, \bibinfo{person}{Aroosh Kumar}, \bibinfo{person}{Jeffery~F. Tian}, \bibinfo{person}{Tadayoshi Kohno}, {and} \bibinfo{person}{Franziska Roesner}.} \bibinfo{year}{2024}\natexlab{}.
\newblock \showarticletitle{When the User Is Inside the User Interface: An Empirical Study of {UI} Security Properties in Augmented Reality}. In \bibinfo{booktitle}{\emph{USENIX Security Symposium}}.
\newblock


\bibitem[Cheng et~al\mbox{.}(2023)]%
        {cheng2023exploring}
\bibfield{author}{\bibinfo{person}{Kaiming Cheng}, \bibinfo{person}{Jeffery~F. Tian}, \bibinfo{person}{Tadayoshi Kohno}, {and} \bibinfo{person}{Franziska Roesner}.} \bibinfo{year}{2023}\natexlab{}.
\newblock \showarticletitle{Exploring User Reactions and Mental Models Towards Perceptual Manipulation Attacks in Mixed Reality}. In \bibinfo{booktitle}{\emph{USENIX Security Symposium}}.
\newblock


\bibitem[Collaborative cataract surgery with Apple Vision Pro(0000)]%
        {visionprosurgery}
Collaborative cataract surgery with Apple Vision Pro
\newblock \bibinfo{howpublished}{\url{https://appleinsider.com/articles/26/04/28/apple-vision-pro-used-for-hundreds-of-cataract-surgeries-in-the-last-year}}.
\newblock
\newblock
\shownote{[Online; accessed 5-Nov-2026]}.


\bibitem[Corbett et~al\mbox{.}(2023)]%
        {corbett2023gazepair}
\bibfield{author}{\bibinfo{person}{Matthew Corbett}, \bibinfo{person}{Jiacheng Shang}, {and} \bibinfo{person}{Bo Ji}.} \bibinfo{year}{2023}\natexlab{}.
\newblock \showarticletitle{GazePair: Efficient Pairing of Augmented Reality Devices Using Gaze Tracking}.
\newblock \bibinfo{journal}{\emph{IEEE Transactions on Mobile Computing}}.
\newblock


\bibitem[De~Brouwer et~al\mbox{.}(2002)]%
        {debrouwer2002quantitative}
\bibfield{author}{\bibinfo{person}{Sophie De~Brouwer}, \bibinfo{person}{Marcus Missal}, \bibinfo{person}{Graham Barnes}, {and} \bibinfo{person}{Philippe Lef{\`e}vre}.} \bibinfo{year}{2002}\natexlab{}.
\newblock \showarticletitle{Quantitative Analysis of Catch-Up Saccades During Sustained Pursuit}.
\newblock \bibinfo{journal}{\emph{Journal of neurophysiology}}.
\newblock


\bibitem[Dolev and Yao(1983)]%
        {dolev1983security}
\bibfield{author}{\bibinfo{person}{Danny Dolev} {and} \bibinfo{person}{Andrew Yao}.} \bibinfo{year}{1983}\natexlab{}.
\newblock \showarticletitle{On the Security of Public Key Protocols}.
\newblock \bibinfo{journal}{\emph{IEEE Transactions on information theory}}.
\newblock


\bibitem[Farrukh et~al\mbox{.}(2023)]%
        {farrukh2023one}
\bibfield{author}{\bibinfo{person}{Habiba Farrukh}, \bibinfo{person}{Muslum~Ozgur Ozmen}, \bibinfo{person}{Faik~Kerem Ors}, {and} \bibinfo{person}{Z~Berkay Celik}.} \bibinfo{year}{2023}\natexlab{}.
\newblock \showarticletitle{One Key to Rule Them All: Secure Group Pairing for Heterogeneous IoT Devices}. In \bibinfo{booktitle}{\emph{IEEE Symposium on Security and Privacy (S\&P)}}.
\newblock


\bibitem[Fomichev et~al\mbox{.}(2021)]%
        {fomichev2021fastzip}
\bibfield{author}{\bibinfo{person}{Mikhail Fomichev}, \bibinfo{person}{Julia Hesse}, \bibinfo{person}{Lars Almon}, \bibinfo{person}{Timm Lippert}, \bibinfo{person}{Jun Han}, {and} \bibinfo{person}{Matthias Hollick}.} \bibinfo{year}{2021}\natexlab{}.
\newblock \showarticletitle{FastZIP: Faster and More Secure Zero-Interaction Pairing}. In \bibinfo{booktitle}{\emph{International Conference on Mobile Systems, Applications, and Services (MobiSys)}}.
\newblock


\bibitem[Gao et~al\mbox{.}(2019)]%
        {gao2019earecho}
\bibfield{author}{\bibinfo{person}{Yang Gao}, \bibinfo{person}{Wei Wang}, \bibinfo{person}{Vir~V Phoha}, \bibinfo{person}{Wei Sun}, {and} \bibinfo{person}{Zhanpeng Jin}.} \bibinfo{year}{2019}\natexlab{}.
\newblock \showarticletitle{EarEcho: Using ear canal echo for wearable authentication}.
\newblock \bibinfo{journal}{\emph{ACM on Interactive, Mobile, Wearable and Ubiquitous Technologies}}.
\newblock


\bibitem[Gerup et~al\mbox{.}(2020)]%
        {gerup2020augmented}
\bibfield{author}{\bibinfo{person}{Jaris Gerup}, \bibinfo{person}{Camilla~B Soerensen}, {and} \bibinfo{person}{Peter Dieckmann}.} \bibinfo{year}{2020}\natexlab{}.
\newblock \showarticletitle{Augmented reality and mixed reality for healthcare education beyond surgery: an integrative review}.
\newblock \bibinfo{journal}{\emph{International journal of medical education}}.
\newblock


\bibitem[Gilbert et~al\mbox{.}(2011)]%
        {gilbert2011youprove}
\bibfield{author}{\bibinfo{person}{Peter Gilbert}, \bibinfo{person}{Jaeyeon Jung}, \bibinfo{person}{Kyungmin Lee}, \bibinfo{person}{Henry Qin}, \bibinfo{person}{Daniel Sharkey}, \bibinfo{person}{Anmol Sheth}, {and} \bibinfo{person}{Landon~P. Cox}.} \bibinfo{year}{2011}\natexlab{}.
\newblock \showarticletitle{YouProve: Authenticity and Fidelity in Mobile Sensing}. In \bibinfo{booktitle}{\emph{ACM Conference on Embedded Networked Sensor Systems (SenSys)}}.
\newblock


\bibitem[Han et~al\mbox{.}(2018)]%
        {han2018you}
\bibfield{author}{\bibinfo{person}{Jun Han}, \bibinfo{person}{Albert~Jin Chung}, \bibinfo{person}{Manal~Kumar Sinha}, \bibinfo{person}{Madhumitha Harishankar}, \bibinfo{person}{Shijia Pan}, \bibinfo{person}{Hae~Young Noh}, \bibinfo{person}{Pei Zhang}, {and} \bibinfo{person}{Patrick Tague}.} \bibinfo{year}{2018}\natexlab{}.
\newblock \showarticletitle{Do You Feel What I Hear? Enabling Autonomous IoT Device Pairing using Different Sensor Types}. In \bibinfo{booktitle}{\emph{IEEE Symposium on Security and Privacy (S\&P)}}.
\newblock


\bibitem[HoloAnatomy Software Suite(0000)]%
        {holoanatomy}
HoloAnatomy Software Suite
\newblock \bibinfo{howpublished}{\url{https://case.edu/holoanatomy/}}.
\newblock
\newblock
\shownote{[Online; accessed 5-Nov-2026]}.


\bibitem[HoloLens locatable camera(0000)]%
        {locatablecamera}
HoloLens locatable camera
\newblock \bibinfo{howpublished}{\url{https://learn.microsoft.com/en-us/windows/mixed-reality/develop/advanced-concepts/locatable-camera-overview}}.
\newblock
\newblock
\shownote{[Online; accessed 5-Nov-2026]}.


\bibitem[House Defender Meta Quest game(2022)]%
        {housedefender}
House Defender Meta Quest game \bibinfo{year}{2022}\natexlab{}.
\newblock \bibinfo{howpublished}{\url{https://www.meta.com/experiences/4963491577060478/}}.
\newblock
\newblock
\shownote{[Online; accessed 5-Nov-2026]}.


\bibitem[Hughes et~al\mbox{.}(2005)]%
        {hughes2005mixed}
\bibfield{author}{\bibinfo{person}{Charles~E Hughes}, \bibinfo{person}{Christopher~B Stapleton}, \bibinfo{person}{Darin~E Hughes}, {and} \bibinfo{person}{Eileen~M Smith}.} \bibinfo{year}{2005}\natexlab{}.
\newblock \showarticletitle{Mixed reality in education, entertainment, and training}.
\newblock \bibinfo{journal}{\emph{IEEE computer graphics and applications}}.
\newblock


\bibitem[Iglewicz and Hoaglin(1993)]%
        {iglewicz1993detect}
\bibfield{author}{\bibinfo{person}{Boris Iglewicz} {and} \bibinfo{person}{David~C Hoaglin}.} \bibinfo{year}{1993}\natexlab{}.
\newblock \bibinfo{booktitle}{\emph{How to Detect and Handle Outliers}}.
\newblock \bibinfo{publisher}{Quality Press}.
\newblock


\bibitem[Komogortsev et~al\mbox{.}(2015)]%
        {komogortsev2015attack}
\bibfield{author}{\bibinfo{person}{Oleg~V. Komogortsev}, \bibinfo{person}{Alexey Karpov}, {and} \bibinfo{person}{Corey~D. Holland}.} \bibinfo{year}{2015}\natexlab{}.
\newblock \showarticletitle{Attack of Mechanical Replicas: Liveness Detection With Eye Movements}.
\newblock \bibinfo{journal}{\emph{IEEE Transactions on Information Forensics and Security}}.
\newblock


\bibitem[Kop{\'a}csi et~al\mbox{.}(2024)]%
        {kopacsi2024gazelock}
\bibfield{author}{\bibinfo{person}{L{\'a}szl{\'o} Kop{\'a}csi}, \bibinfo{person}{Tobias~Sebastian Schneider}, \bibinfo{person}{Chiara Karr}, \bibinfo{person}{Michael Barz}, {and} \bibinfo{person}{Daniel Sonntag}.} \bibinfo{year}{2024}\natexlab{}.
\newblock \showarticletitle{GazeLock: Gaze- and Lock Pattern-Based Authentication}. In \bibinfo{booktitle}{\emph{ACM Symposium on Virtual Reality Software and Technology}}.
\newblock


\bibitem[Krawczyk(2010)]%
        {krawczyk2010cryptographic}
\bibfield{author}{\bibinfo{person}{Hugo Krawczyk}.} \bibinfo{year}{2010}\natexlab{}.
\newblock \showarticletitle{Cryptographic Extraction and Key Derivation: The HKDF Scheme}. In \bibinfo{booktitle}{\emph{Annual Cryptology Conference}}. \bibinfo{publisher}{Springer}.
\newblock


\bibitem[Kwon et~al\mbox{.}(2020)]%
        {kwon2020imutube}
\bibfield{author}{\bibinfo{person}{Hyeokhyen Kwon}, \bibinfo{person}{Catherine Tong}, \bibinfo{person}{Harish Haresamudram}, \bibinfo{person}{Yan Gao}, \bibinfo{person}{Gregory~D. Abowd}, \bibinfo{person}{Nicholas~D. Lane}, {and} \bibinfo{person}{Thomas Pl{\"o}tz}.} \bibinfo{year}{2020}\natexlab{}.
\newblock \showarticletitle{IMUTube: Automatic Extraction of Virtual on-body Accelerometryfrom Video for Human Activity Recognition}.
\newblock \bibinfo{journal}{\emph{ACM on Interactive, Mobile, Wearable and Ubiquitous Technologies}}.
\newblock


\bibitem[Lan et~al\mbox{.}(2022)]%
        {lan2022eyesyn}
\bibfield{author}{\bibinfo{person}{Guohao Lan}, \bibinfo{person}{Tim Scargill}, {and} \bibinfo{person}{Maria Gorlatova}.} \bibinfo{year}{2022}\natexlab{}.
\newblock \showarticletitle{{EyeSyn}: Psychology-inspired Eye Movement Synthesis for Gaze-based Activity Recognition}. In \bibinfo{booktitle}{\emph{International Conference on Information Processing in Sensor Networks (IPSN)}}.
\newblock


\bibitem[Lebeck et~al\mbox{.}(2018)]%
        {lebeck2018towards}
\bibfield{author}{\bibinfo{person}{Kiron Lebeck}, \bibinfo{person}{Kimberly Ruth}, \bibinfo{person}{Tadayoshi Kohno}, {and} \bibinfo{person}{Franziska Roesner}.} \bibinfo{year}{2018}\natexlab{}.
\newblock \showarticletitle{Towards Security and Privacy for Multi-User Augmented Reality: Foundations with End Users}. In \bibinfo{booktitle}{\emph{IEEE Symposium on Security and Privacy (S\&P)}}.
\newblock


\bibitem[Lee et~al\mbox{.}(2020)]%
        {lee2020shared}
\bibfield{author}{\bibinfo{person}{Benjamin Lee}, \bibinfo{person}{Xiaoyun Hu}, \bibinfo{person}{Maxime Cordeil}, \bibinfo{person}{Arnaud Prouzeau}, \bibinfo{person}{Bernhard Jenny}, {and} \bibinfo{person}{Tim Dwyer}.} \bibinfo{year}{2020}\natexlab{}.
\newblock \showarticletitle{Shared surfaces and spaces: Collaborative data visualisation in a co-located immersive environment}.
\newblock \bibinfo{journal}{\emph{IEEE Transactions on Visualization and Computer Graphics}}.
\newblock


\bibitem[Li et~al\mbox{.}(2016)]%
        {li2016whose}
\bibfield{author}{\bibinfo{person}{Sugang Li}, \bibinfo{person}{Ashwin Ashok}, \bibinfo{person}{Yanyong Zhang}, \bibinfo{person}{Chenren Xu}, \bibinfo{person}{Janne Lindqvist}, {and} \bibinfo{person}{Marco Gruteser}.} \bibinfo{year}{2016}\natexlab{}.
\newblock \showarticletitle{Whose Move Is It Anyway? Authenticating Smart Wearable Devices Using Unique Head Movement Patterns}. In \bibinfo{booktitle}{\emph{IEEE International Conference on Pervasive Computing and Communications (PerCom)}}.
\newblock


\bibitem[Li et~al\mbox{.}(2020)]%
        {li2020t2pair}
\bibfield{author}{\bibinfo{person}{Xiaopeng Li}, \bibinfo{person}{Qiang Zeng}, \bibinfo{person}{Lannan Luo}, {and} \bibinfo{person}{Tongbo Luo}.} \bibinfo{year}{2020}\natexlab{}.
\newblock \showarticletitle{T2Pair: Secure and Usable Pairing for Heterogeneous IoT Devices}. In \bibinfo{booktitle}{\emph{ACM SIGSAC Conference on Computer and Communications Security (CCS)}}.
\newblock


\bibitem[Lisberger(2010)]%
        {lisberger2010visual}
\bibfield{author}{\bibinfo{person}{Stephen~G. Lisberger}.} \bibinfo{year}{2010}\natexlab{}.
\newblock \showarticletitle{Visual guidance of smooth pursuit eye movements: sensation, action, and what happens in between}.
\newblock \bibinfo{journal}{\emph{Neuron}}.
\newblock


\bibitem[Liu et~al\mbox{.}(2024)]%
        {liu2024provcam}
\bibfield{author}{\bibinfo{person}{Yuxin Liu}, \bibinfo{person}{Zhihao Yao}, \bibinfo{person}{Mingyi Chen}, \bibinfo{person}{Ardalan Amiri~Sani}, \bibinfo{person}{Sharad Agarwal}, {and} \bibinfo{person}{Gene Tsudik}.} \bibinfo{year}{2024}\natexlab{}.
\newblock \showarticletitle{ProvCam: A Camera Module with Self-Contained TCB for Producing Verifiable Videos}. In \bibinfo{booktitle}{\emph{International Conference on Mobile Computing and Networking (MobiCom)}}.
\newblock


\bibitem[Lorimer(1982)]%
        {leastsquaresolution1}
\bibfield{author}{\bibinfo{person}{John~W Lorimer}.} \bibinfo{year}{1982}\natexlab{}.
\newblock \showarticletitle{The least-squares intersection of a family of lines and its application to phase equilibria}.
\newblock \bibinfo{journal}{\emph{Canadian Journal of Chemistry}}.
\newblock


\bibitem[Luo et~al\mbox{.}(2020)]%
        {luo2020oculock}
\bibfield{author}{\bibinfo{person}{Shiqing Luo}, \bibinfo{person}{Anh Nguyen}, \bibinfo{person}{Chen Song}, \bibinfo{person}{Feng Lin}, \bibinfo{person}{Wenyao Xu}, {and} \bibinfo{person}{Zhisheng Yan}.} \bibinfo{year}{2020}\natexlab{}.
\newblock \showarticletitle{OcuLock: Exploring Human Visual System for Authentication in Virtual Reality Head-mounted Display}. In \bibinfo{booktitle}{\emph{Network and Distributed System Security Symposium (NDSS)}}.
\newblock


\bibitem[Mathur et~al\mbox{.}(2011)]%
        {mathur2011proximate}
\bibfield{author}{\bibinfo{person}{Suhas Mathur}, \bibinfo{person}{Robert Miller}, \bibinfo{person}{Alexander Varshavsky}, \bibinfo{person}{Wade Trappe}, {and} \bibinfo{person}{Narayan Mandayam}.} \bibinfo{year}{2011}\natexlab{}.
\newblock \showarticletitle{ProxiMate: Proximity-based Secure Pairing using AmbientWireless Signals}. In \bibinfo{booktitle}{\emph{International conference on Mobile systems, applications, and services}}.
\newblock


\bibitem[Mayrhofer and Gellersen(2009)]%
        {mayrhofer2009shake}
\bibfield{author}{\bibinfo{person}{Rene Mayrhofer} {and} \bibinfo{person}{Hans Gellersen}.} \bibinfo{year}{2009}\natexlab{}.
\newblock \showarticletitle{{Shake Well Before Use: Intuitive and Secure Pairing of Mobile Devices}}.
\newblock \bibinfo{journal}{\emph{IEEE Transactions on Mobile Computing}}.
\newblock


\bibitem[McCune et~al\mbox{.}(2005)]%
        {mccune2005seeing}
\bibfield{author}{\bibinfo{person}{Jonathan~M McCune}, \bibinfo{person}{Adrian Perrig}, {and} \bibinfo{person}{Michael~K Reiter}.} \bibinfo{year}{2005}\natexlab{}.
\newblock \showarticletitle{Seeing-Is-Believing: Using Camera Phones for Human-Verifiable Authentication}. In \bibinfo{booktitle}{\emph{IEEE Symposium on Security and Privacy (S\&P)}}.
\newblock


\bibitem[MediaPipe Hand Landmark Detection(0000)]%
        {mediapipe}
MediaPipe Hand Landmark Detection
\newblock \bibinfo{howpublished}{\url{https://developers.google.com/mediapipe/solutions/vision/hand_landmarker}}.
\newblock
\newblock
\shownote{[Online; accessed 5-Nov-2026]}.


\bibitem[Meert et~al\mbox{.}(2020)]%
        {meert_2022_7158824}
\bibfield{author}{\bibinfo{person}{Wannes Meert}, \bibinfo{person}{Kilian Hendrickx}, {and} \bibinfo{person}{Toon~Van Craenendonck}.} \bibinfo{year}{2020}\natexlab{}.
\newblock \bibinfo{title}{wannesm/dtaidistance v2.0.0}.
\newblock \bibinfo{howpublished}{\url{https://doi.org/10.5281/zenodo.3981067}}.
\newblock


\bibitem[Mengascini et~al\mbox{.}(2024)]%
        {mengascini2024big}
\bibfield{author}{\bibinfo{person}{Andrea Mengascini}, \bibinfo{person}{Ryan Aurelio}, {and} \bibinfo{person}{Giancarlo Pellegrino}.} \bibinfo{year}{2024}\natexlab{}.
\newblock \showarticletitle{The Big Brother’s New Playground: Unmasking the Illusion of Privacy in Web Metaverses from a Malicious User’s Perspective}. In \bibinfo{booktitle}{\emph{ACM SIGSAC Conference on Computer and Communications Security (CCS)}}.
\newblock


\bibitem[{Meta}(0000)]%
        {questattestation}
\bibfield{author}{\bibinfo{person}{{Meta}}.}
\newblock \bibinfo{title}{Platform Integrity Attestation {API}, {Meta} {Horizon} Developer Documentation}.
\newblock \bibinfo{howpublished}{\url{https://developers.meta.com/horizon/documentation/native/ps-attestation-api/}}.
\newblock
\newblock
\shownote{[Online; accessed 5-Nov-2026]}.


\bibitem[Meta Quest 3(0000)]%
        {quest3}
Meta Quest 3
\newblock \bibinfo{howpublished}{\url{https://www.meta.com/quest/quest-3/}}.
\newblock
\newblock
\shownote{[Online; accessed 5-Nov-2026]}.


\bibitem[{Microsoft}(0000a)]%
        {hololens2security}
\bibfield{author}{\bibinfo{person}{{Microsoft}}.}
\newblock \bibinfo{title}{Hardware-backed integrity and runtime attestation on {HoloLens} 2}.
\newblock \bibinfo{howpublished}{\url{https://learn.microsoft.com/en-us/hololens/security-hardware-backed-integrity}}.
\newblock
\newblock
\shownote{[Online; accessed 5-Nov-2026]}.


\bibitem[{Microsoft}(0000b)]%
        {mrtkhandjoints}
\bibfield{author}{\bibinfo{person}{{Microsoft}}.}
\newblock \bibinfo{title}{{TrackedHandJoint} Enum, {Mixed Reality Toolkit}}.
\newblock \bibinfo{howpublished}{\url{https://learn.microsoft.com/en-us/dotnet/api/mixedreality.toolkit.trackedhandjoint?view=mrtkcore-3.2}}.
\newblock
\newblock
\shownote{[Online; accessed 5-Nov-2026]}.


\bibitem[Microsoft Azure Spatial Anchors(0000)]%
        {spatialanchors}
Microsoft Azure Spatial Anchors
\newblock \bibinfo{howpublished}{\url{https://learn.microsoft.com/en-us/windows/mixed-reality/design/spatial-anchors}}.
\newblock
\newblock
\shownote{[Online; accessed 5-Nov-2026]}.


\bibitem[Microsoft Extended Eye Tracking(0000)]%
        {extendedeyetracking}
Microsoft Extended Eye Tracking
\newblock \bibinfo{howpublished}{\url{https://learn.microsoft.com/en-us/windows/mixed-reality/develop/unity/extended-eye-tracking-unity}}.
\newblock
\newblock
\shownote{[Online; accessed 5-Nov-2026]}.


\bibitem[Microsoft HoloLens 2(0000)]%
        {hololens2}
Microsoft HoloLens 2
\newblock \bibinfo{howpublished}{\url{https://learn.microsoft.com/hololens/hololens2-hardware}}.
\newblock
\newblock
\shownote{[Online; accessed 5-Nov-2026]}.


\bibitem[Microsoft HoloLens becomes an AR assistant for spinal surgery(0000)]%
        {hololenssurgery}
Microsoft HoloLens becomes an AR assistant for spinal surgery
\newblock \bibinfo{howpublished}{\url{https://www.engadget.com/2017-05-05-microsoft-hololens-becomes-an-ar-assistant-for-spinal-surgery.html}}.
\newblock
\newblock
\shownote{[Online; accessed 5-Nov-2026]}.


\bibitem[Miettinen et~al\mbox{.}(2014)]%
        {miettinen2014context}
\bibfield{author}{\bibinfo{person}{Markus Miettinen}, \bibinfo{person}{N. Asokan}, \bibinfo{person}{Thien~Duc Nguyen}, \bibinfo{person}{Ahmad-Reza Sadeghi}, {and} \bibinfo{person}{Majid Sobhani}.} \bibinfo{year}{2014}\natexlab{}.
\newblock \showarticletitle{Context-Based Zero-Interaction Pairing and Key Evolution for Advanced Personal Devices}. In \bibinfo{booktitle}{\emph{ACM SIGSAC Conference on Computer and Communications Security (CCS)}}.
\newblock


\bibitem[MRTK hand tracking(0000)]%
        {mrtkhandtracking}
MRTK hand tracking
\newblock \bibinfo{howpublished}{\url{https://learn.microsoft.com/en-us/windows/mixed-reality/mrtk-unity/features/input/hand-tracking}}.
\newblock
\newblock
\shownote{[Online; accessed 5-Nov-2026]}.


\bibitem[Mukherjee et~al\mbox{.}(2025)]%
        {mukherjee2025shadowed}
\bibfield{author}{\bibinfo{person}{Chandrika Mukherjee}, \bibinfo{person}{Reham Mohamed}, \bibinfo{person}{Arjun Arunasalam}, \bibinfo{person}{Habiba Farrukh}, {and} \bibinfo{person}{Z.~Berkay Celik}.} \bibinfo{year}{2025}\natexlab{}.
\newblock \showarticletitle{Shadowed Realities: An Investigation of {UI} Attacks in {WebXR}}. In \bibinfo{booktitle}{\emph{USENIX Security Symposium}}.
\newblock


\bibitem[Mustafa et~al\mbox{.}(2018)]%
        {mustafa2018unsure}
\bibfield{author}{\bibinfo{person}{Tahrima Mustafa}, \bibinfo{person}{Richard Matovu}, \bibinfo{person}{Abdul Serwadda}, {and} \bibinfo{person}{Nicholas Muirhead}.} \bibinfo{year}{2018}\natexlab{}.
\newblock \showarticletitle{Unsure How to Authenticate on Your VR Headset? Come on, Use Your Head!}. In \bibinfo{booktitle}{\emph{ACM International Workshop on Security and Privacy Analytics}}.
\newblock


\bibitem[Olade et~al\mbox{.}(2020)]%
        {olade2020biomove}
\bibfield{author}{\bibinfo{person}{Ilesanmi Olade}, \bibinfo{person}{Charles Fleming}, {and} \bibinfo{person}{Hai-Ning Liang}.} \bibinfo{year}{2020}\natexlab{}.
\newblock \showarticletitle{{BioMove: Biometric User Identification from Human Kinesiological Movements for Virtual Reality Systems}}.
\newblock \bibinfo{journal}{\emph{Sensors}}.
\newblock


\bibitem[Pearson(1895)]%
        {pearson1895note}
\bibfield{author}{\bibinfo{person}{Karl Pearson}.} \bibinfo{year}{1895}\natexlab{}.
\newblock \showarticletitle{Note on regression and inheritance in the case of two parents}.
\newblock \bibinfo{journal}{\emph{proceedings of the royal society of London}}.
\newblock


\bibitem[Pfeuffer et~al\mbox{.}(2019)]%
        {pfeuffer2019behavioural}
\bibfield{author}{\bibinfo{person}{Ken Pfeuffer}, \bibinfo{person}{Matthias~J Geiger}, \bibinfo{person}{Sarah Prange}, \bibinfo{person}{Lukas Mecke}, \bibinfo{person}{Daniel Buschek}, {and} \bibinfo{person}{Florian Alt}.} \bibinfo{year}{2019}\natexlab{}.
\newblock \showarticletitle{{Behavioural Biometrics in VR: Identifying People from Body Motion and Relations in Virtual Reality}}. In \bibinfo{booktitle}{\emph{CHI Conference on Human Factors in Computing Systems}}.
\newblock


\bibitem[Ruth et~al\mbox{.}(2019)]%
        {ruth2019secure}
\bibfield{author}{\bibinfo{person}{Kimberly Ruth}, \bibinfo{person}{Tadayoshi Kohno}, {and} \bibinfo{person}{Franziska Roesner}.} \bibinfo{year}{2019}\natexlab{}.
\newblock \showarticletitle{Secure {Multi-User} Content Sharing for Augmented Reality Applications}. In \bibinfo{booktitle}{\emph{USENIX Security Symposium}}.
\newblock


\bibitem[Saber City Meta Quest game(2023)]%
        {sabercity}
Saber City Meta Quest game \bibinfo{year}{2023}\natexlab{}.
\newblock \bibinfo{howpublished}{\url{https://www.meta.com/experiences/5506118112826917/}}.
\newblock
\newblock
\shownote{[Online; accessed 5-Nov-2026]}.


\bibitem[Sakoe and Chiba(1978)]%
        {sakoe1978dynamic}
\bibfield{author}{\bibinfo{person}{Hiroaki Sakoe} {and} \bibinfo{person}{Seibi Chiba}.} \bibinfo{year}{1978}\natexlab{}.
\newblock \showarticletitle{Dynamic Programming Algorithm Optimization for Spoken Word Recognition}.
\newblock \bibinfo{journal}{\emph{IEEE Transactions on Acoustics, Speech, and Signal Processing}}.
\newblock


\bibitem[Samsung Galaxy XR and Android XR(0000)]%
        {galaxyxr}
Samsung Galaxy XR and Android XR
\newblock \bibinfo{howpublished}{\url{https://news.samsung.com/global/connected-creative-expanded-android-xrs-next-wave-of-innovation-enhances-the-galaxy-xr-experience}}.
\newblock
\newblock
\shownote{[Online; accessed 5-Nov-2026]}.


\bibitem[Saroiu and Wolman(2010)]%
        {saroiu2010sensor}
\bibfield{author}{\bibinfo{person}{Stefan Saroiu} {and} \bibinfo{person}{Alec Wolman}.} \bibinfo{year}{2010}\natexlab{}.
\newblock \showarticletitle{I Am a Sensor, and I Approve This Message}. In \bibinfo{booktitle}{\emph{ACM Workshop on Mobile Computing Systems and Applications (HotMobile)}}.
\newblock


\bibitem[School VR Subjects: Chemistry Science Resources(0000)]%
        {chemVR}
School VR Subjects: Chemistry Science Resources
\newblock \bibinfo{howpublished}{\url{https://www.classvr.com/vr-ar-resources/science-chemistry-vr-teaching-resources/}}.
\newblock
\newblock
\shownote{[Online; accessed 5-Nov-2026]}.


\bibitem[Selesnick and Burrus(1998)]%
        {selesnick1998generalized}
\bibfield{author}{\bibinfo{person}{Ivan~W Selesnick} {and} \bibinfo{person}{C~Sidney Burrus}.} \bibinfo{year}{1998}\natexlab{}.
\newblock \showarticletitle{Generalized Digital Butterworth Filter Design}.
\newblock \bibinfo{journal}{\emph{IEEE Transactions on signal processing}}.
\newblock


\bibitem[Sereno et~al\mbox{.}(2022)]%
        {sereno2020collaborative}
\bibfield{author}{\bibinfo{person}{Mickael Sereno}, \bibinfo{person}{Xiyao Wang}, \bibinfo{person}{Lonni Besançon}, \bibinfo{person}{Michael~J. McGuffin}, {and} \bibinfo{person}{Tobias Isenberg}.} \bibinfo{year}{2022}\natexlab{}.
\newblock \showarticletitle{Collaborative Work in Augmented Reality: A Survey}.
\newblock \bibinfo{journal}{\emph{IEEE Transactions on Visualization and Computer Graphics}}.
\newblock


\bibitem[Shen et~al\mbox{.}(2019b)]%
        {shen2019tap2pair}
\bibfield{author}{\bibinfo{person}{Jianfei Shen}, \bibinfo{person}{Tengxiang Zhang}, {and} \bibinfo{person}{Yiqiang Chen}.} \bibinfo{year}{2019}\natexlab{b}.
\newblock \showarticletitle{Tap2pair: Associating wireless devices with tapping}. In \bibinfo{booktitle}{\emph{ACM International Joint Conference on Pervasive and Ubiquitous Computing and ACM International Symposium on Wearable Computers}}.
\newblock


\bibitem[Shen et~al\mbox{.}(2019a)]%
        {shen2018gaitlock}
\bibfield{author}{\bibinfo{person}{Yiran Shen}, \bibinfo{person}{Hongkai Wen}, \bibinfo{person}{Chengwen Luo}, \bibinfo{person}{Weitao Xu}, \bibinfo{person}{Tao Zhang}, \bibinfo{person}{Wen Hu}, {and} \bibinfo{person}{Daniela Rus}.} \bibinfo{year}{2019}\natexlab{a}.
\newblock \showarticletitle{GaitLock: Protect Virtual and Augmented Reality Headsets Using Gait}.
\newblock \bibinfo{journal}{\emph{IEEE Transactions on Dependable and Secure Computing}}.
\newblock


\bibitem[Slocum et~al\mbox{.}(2024)]%
        {slocum2024doesnt}
\bibfield{author}{\bibinfo{person}{Carter Slocum}, \bibinfo{person}{Yicheng Zhang}, \bibinfo{person}{Erfan Shayegani}, \bibinfo{person}{Pedram Zaree}, \bibinfo{person}{Nael Abu-Ghazaleh}, {and} \bibinfo{person}{Jiasi Chen}.} \bibinfo{year}{2024}\natexlab{}.
\newblock \showarticletitle{That Doesn{\textquoteright}t Go There: Attacks on Shared State in {Multi-User} Augmented Reality Applications}. In \bibinfo{booktitle}{\emph{USENIX Security Symposium}}.
\newblock


\bibitem[Sluganovic et~al\mbox{.}(2020)]%
        {sluganovic2020tap}
\bibfield{author}{\bibinfo{person}{Ivo Sluganovic}, \bibinfo{person}{Mihael Liskij}, \bibinfo{person}{Ante Derek}, {and} \bibinfo{person}{Ivan Martinovic}.} \bibinfo{year}{2020}\natexlab{}.
\newblock \showarticletitle{Tap-Pair: Using Spatial Secrets for Single-Tap Device Pairing ofAugmented Reality Headsets}. In \bibinfo{booktitle}{\emph{ACM Conference on Data and Application Security and Privacy}}.
\newblock


\bibitem[Sluganovic et~al\mbox{.}(2017)]%
        {sluganovic2017holopair}
\bibfield{author}{\bibinfo{person}{Ivo Sluganovic}, \bibinfo{person}{Matej Serbec}, \bibinfo{person}{Ante Derek}, {and} \bibinfo{person}{Ivan Martinovic}.} \bibinfo{year}{2017}\natexlab{}.
\newblock \showarticletitle{HoloPair: Securing Shared Augmented Reality Using Microsoft HoloLens}. In \bibinfo{booktitle}{\emph{Annual Computer Security Applications Conference}}.
\newblock


\bibitem[Stajano(2002)]%
        {stajano2002security}
\bibfield{author}{\bibinfo{person}{Frank Stajano}.} \bibinfo{year}{2002}\natexlab{}.
\newblock \showarticletitle{Security for whom? The shifting security assumptions of pervasive computing}. In \bibinfo{booktitle}{\emph{International Symposium on Software Security}}.
\newblock


\bibitem[Tu et~al\mbox{.}(2018)]%
        {tu2018injected}
\bibfield{author}{\bibinfo{person}{Yazhou Tu}, \bibinfo{person}{Zhiqiang Lin}, \bibinfo{person}{Insup Lee}, {and} \bibinfo{person}{Xiali Hei}.} \bibinfo{year}{2018}\natexlab{}.
\newblock \showarticletitle{Injected and Delivered: Fabricating Implicit Control over Actuation Systems by Spoofing Inertial Sensors}. In \bibinfo{booktitle}{\emph{USENIX Security Symposium}}.
\newblock


\bibitem[Ungureanu et~al\mbox{.}(2020)]%
        {ungureanu2020hololens}
\bibfield{author}{\bibinfo{person}{Dorin Ungureanu}, \bibinfo{person}{Federica Bogo}, \bibinfo{person}{Silvano Galliani}, \bibinfo{person}{Pooja Sama}, \bibinfo{person}{Xin Duan}, \bibinfo{person}{Casey Meekhof}, \bibinfo{person}{Jan St{\"u}hmer}, \bibinfo{person}{Thomas~J Cashman}, \bibinfo{person}{Bugra Tekin}, \bibinfo{person}{Johannes~L Sch{\"o}nberger}, \bibinfo{person}{Pawel Olszta}, {and} \bibinfo{person}{Marc Pollefeys}.} \bibinfo{year}{2020}\natexlab{}.
\newblock \showarticletitle{HoloLens 2 Research Mode as a Tool for Computer Vision Research}.
\newblock \bibinfo{journal}{\emph{arXiv preprint arXiv:2008.11239}}.
\newblock


\bibitem[U.S. Army approves Anduril takeover of IVAS program(0000)]%
        {armyivas}
U.S. Army approves Anduril takeover of IVAS program
\newblock \bibinfo{howpublished}{\url{https://breakingdefense.com/2025/04/anduril-gets-green-light-from-army-to-take-over-microsofts-ivas-project-exec/}}.
\newblock
\newblock
\shownote{[Online; accessed 5-Nov-2026]}.


\bibitem[Yang et~al\mbox{.}(2016)]%
        {yang2016free}
\bibfield{author}{\bibinfo{person}{Yulong Yang}, \bibinfo{person}{Gradeigh~D Clark}, \bibinfo{person}{Janne Lindqvist}, {and} \bibinfo{person}{Antti Oulasvirta}.} \bibinfo{year}{2016}\natexlab{}.
\newblock \showarticletitle{Free-Form Gesture Authentication in the Wild}. In \bibinfo{booktitle}{\emph{ACM Conference on Human Factors in Computing Systems (CHI)}}.
\newblock


\bibitem[Zhang et~al\mbox{.}(2017)]%
        {zhang2017proximity}
\bibfield{author}{\bibinfo{person}{Jiansong Zhang}, \bibinfo{person}{Zeyu Wang}, \bibinfo{person}{Zhice Yang}, {and} \bibinfo{person}{Qian Zhang}.} \bibinfo{year}{2017}\natexlab{}.
\newblock \showarticletitle{Proximity Based IoT Device Authentication}. In \bibinfo{booktitle}{\emph{IEEE INFOCOM conference on computer communications}}.
\newblock


\bibitem[Zhang et~al\mbox{.}(2018)]%
        {zhang2018continuous}
\bibfield{author}{\bibinfo{person}{Yongtuo Zhang}, \bibinfo{person}{Wen Hu}, \bibinfo{person}{Weitao Xu}, \bibinfo{person}{Chun~Tung Chou}, {and} \bibinfo{person}{Jiankun Hu}.} \bibinfo{year}{2018}\natexlab{}.
\newblock \showarticletitle{Continuous Authentication Using Eye Movement Response of Implicit Visual Stimuli}.
\newblock \bibinfo{journal}{\emph{Proceedings of the ACM on Interactive, Mobile, Wearable and Ubiquitous Technologies}}.
\newblock


\bibitem[Zhu et~al\mbox{.}(2023)]%
        {zhu2023soundlock}
\bibfield{author}{\bibinfo{person}{Huadi Zhu}, \bibinfo{person}{Mingyan Xiao}, \bibinfo{person}{Demoria Sherman}, {and} \bibinfo{person}{Ming Li}.} \bibinfo{year}{2023}\natexlab{}.
\newblock \showarticletitle{SoundLock: A Novel User Authentication Scheme for VR Devices Using Auditory-Pupillary Response}. In \bibinfo{booktitle}{\emph{Network and Distributed System Security Symposium (NDSS)}}.
\newblock


\end{thebibliography}
